\documentclass[reprint,twocolumn,aps,pra]{revtex4-2}
\usepackage{amsfonts}
\usepackage{amsmath}
\usepackage{amssymb}
\usepackage{charter}
\usepackage{graphicx}
\usepackage{float}
\usepackage{subfigure}
\usepackage{epstopdf}
\usepackage{color}
\usepackage{tocvsec2}
\usepackage{enumerate}
\usepackage{dcolumn}
\usepackage{bm}

\begin{document}

\title{Enhanced phase estimation of an SU(1,1) interferometer via
internally tunable coherent superposition of photon addition}
\author{Qingqian Kang$^{1,*}$}
\author{Teng Zhao$^{2}$}
\author{Cunjin Liu$^{2}$}
\author{Xin Su$^{2}$}
\author{Xin Wang$^{2}$}
\author{Liyun Hu$^{2,}$}
\thanks{Corresponding authors: kqqlplcx@163.com, hlyun@jxnu.edu.cn}
\affiliation{
\textsuperscript{1}\textit{School of Photoelectric Engineering, Jiangxi Modern Polytechnic College, Nanchang 330095, China}\\
\textsuperscript{2}\textit{Center for Quantum Science and Technology, Jiangxi Normal University, Nanchang 330022, China}}

\begin{abstract}
We propose a scheme to improve the phase estimation of an SU(1,1) interferometer
by incorporating an internally tunable coherent superposition of photon addition (CSPA) operation.
We analytically evaluate the phase sensitivity and the quantum Fisher information (QFI)
under both ideal lossless and realistic internal photon loss conditions.
Optimizing the superposition weight and relative phase enhances both metrics relative to the standard SU(1,1) interferometer and localized single-path photon addition, with the advantage persisting under internal photon loss. Notably, at a fixed total internal mean photon number $N$ in the lossless regime, single-path photon addition underperforms the standard baseline under homodyne detection, whereas the optimized CSPA scheme outperforms single-path addition and surpasses the standard baseline for $N>8$.
We further distinguish the enhancement mechanisms in the lossless regime: whereas the QFI increase reflects an enlarged photon-number variance in the phase-encoding arm accompanied by a higher intramode-to-intermode intensity correlation ratio, the homodyne precision gain relies directly on inter-path coherence. Relative to an incoherent mixture sharing the same joint photon-number distribution, the CSPA state yields a smaller phase uncertainty because the fractional reduction in output quadrature variance outweighs that in the squared phase-response slope.
Our results provide an effective approach for optimizing SU(1,1) interferometers and designing loss-tolerant quantum sensors.

\end{abstract}

\maketitle

\section{Introduction}

Quantum metrology uses quantum resources such as entanglement and squeezing to beat the standard quantum limit (SQL) \cite{1,2} and approach the Heisenberg limit (HL) \cite{2,131}. In particular, quantum phase estimation plays a central role in gravitational-wave detection \cite{4,5}, atomic clocks and spectroscopy \cite{6,7}, and optical rotation sensing \cite{8,9}. Because interferometers provide a natural platform for encoding optical phase shifts, quantum-enhanced optical interferometry has attracted sustained theoretical and experimental interest \cite{10,11,12,121,122,123}.

In contrast to the conventional Mach-Zehnder interferometer, the SU(1,1) interferometer introduced by Yurke et al.~\cite{13} replaces passive beam splitters with active optical parametric amplifiers (OPAs). The first OPA creates quantum correlations between the two arms, and the second OPA recombines the modes to enhance the phase-carrying signal relative to quantum noise, enabling phase sensitivity beyond the SQL \cite{12,121}. In practice, however, internal photon loss severely limits this advantage: coupling to environmental vacuum modes degrades the intermode nonclassical correlations and restricts the achievable phase-estimation precision \cite{15,16}.

To improve interferometric sensitivity and mitigate the impact of photon loss, non-Gaussian state engineering has been studied extensively \cite{132,17,18,19,20,21,23}. Operations such as photon subtraction (PS) \cite{17,18,14}, photon addition (PA) \cite{a7,20,erkilic2026}, photon catalysis \cite{132}, and number-conserving operations \cite{21} transform Gaussian probes into non-Gaussian states, modifying their photon-number statistics and enhancing the quantum Fisher information (QFI) \cite{21,23}. Most existing schemes, however, apply such operations locally to a single arm (or independently to each arm) of the interferometer. Because they act separately on individual modes rather than coherently across both paths, these local operations cannot exploit tunable quantum interference between different non-Gaussian pathways in the two arms.

Coherent superpositions of non-Gaussian operations offer a flexible approach to quantum state engineering \cite{24,25,26,261}. Superposing PA and PS can enhance nonclassicality \cite{27}, emulate photon-number-dependent quantum operations \cite{25}, and generate macroscopic-microscopic hybrid entanglement \cite{24,28}. When delocalized coherently across multiple optical modes, such operations can also strengthen continuous-variable entanglement \cite{29} and probe multimode nonlocality \cite{30}. Importantly, these schemes are experimentally accessible: in low-gain spontaneous parametric down-conversion, erasing the which-path information of the heralding idler photon with linear optics implements coherent multimode PA, as demonstrated for hybrid entanglement generation \cite{24} and multimode state engineering \cite{26}. Moreover, prior experiments demonstrating remote phase sensing via coherent single-photon addition \cite{31} further support the feasibility of coherently superposing such non-Gaussian operations.

Motivated by these advances, we propose a scheme that incorporates an internally tunable coherent superposition of photon addition (CSPA) into an SU(1,1) interferometer. Unlike single-arm PA, coherently superposing photon addition across the two internal arms allows the two addition pathways to interfere, and this interference can be tuned by varying their relative weight $\theta$ and relative phase $\phi_s$. Here, we investigate whether such tunable interference between the addition pathways can improve phase-estimation precision under both ideal lossless and realistic internal-loss conditions.

The remainder of the paper is organized as follows. Section~II introduces the theoretical model of the CSPA-enhanced SU(1,1) interferometer and outlines the generating-function formalism. Section~III analyzes the homodyne phase sensitivity under lossless and lossy conditions and compares the results with the SQL and the HL. Section~IV evaluates the QFI and the corresponding quantum Cram\'{e}r-Rao bound (QCRB) in both ideal and dissipative regimes. Section~V examines the enhancement mechanisms via intramode and intermode correlations, a comparison with an incoherent mixture, and a quadrature-noise versus phase-response decomposition. Finally, Sec.~VI summarizes our main findings.

\section{Model}

\label{sec:model}

\subsection{CSPA-enhanced SU(1,1) interferometer}

\begin{figure}[tph]
\centering
\includegraphics[width=0.95\columnwidth]{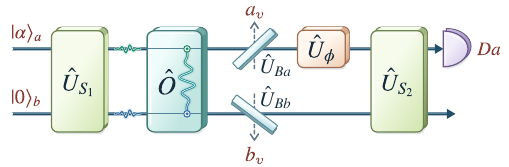}
\caption{Schematic of the proposed SU(1,1) interferometer incorporating the coherent superposition of photon addition (CSPA) operation. The input states are $|\alpha\rangle_a$ and $|0\rangle_b$. Internal photon losses in both arms are modeled by fictitious beam splitters $\hat{U}_{Ba}$ and $\hat{U}_{Bb}$ coupling modes $a$ and $b$ to vacuum modes with annihilation operators $\hat{a}_v$ and $\hat{b}_v$. Here, $\hat{U}_{S1}$ and $\hat{U}_{S2}$ denote the two OPAs, $\hat{O}$ is the CSPA operator, $\hat{U}_\phi$ represents the phase shift in mode $a$, and $\mathrm{Da}$ indicates homodyne detection on output mode $a$.}
\label{fig:model}
\end{figure}

Fig.~\ref{fig:model} shows a schematic of the proposed CSPA-enhanced SU(1,1) interferometer. The standard SU(1,1) interferometer consists of two OPAs and a linear phase shifter. In our scheme, the system is initialized in the product state $|\Psi_{\mathrm{in}}\rangle = |\alpha\rangle_a |0\rangle_b$, with a coherent state in mode $a$ and the vacuum state in mode $b$.

The first OPA is described by the two-mode squeezing operator $\hat{U}_{S1}(\xi_1)=\exp(\xi_1^{*}\hat{a}\hat{b}-\xi_1\hat{a}^{\dagger}\hat{b}^{\dagger})$, where $\hat{a}$ ($\hat{b}$) and $\hat{a}^{\dagger}$ ($\hat{b}^{\dagger}$) are the photon annihilation and creation operators for mode $a$ (mode $b$), respectively. The complex squeezing parameter is written as $\xi_1=g_1 e^{i\theta_1}$, where $g_1 \ge 0$ is the parametric gain and $\theta_1$ is the squeezing angle. For simplicity, we set $g_1=g$ and $\theta_1=0$, yielding $\hat{U}_{S1}(g)=\exp[g(\hat{a}\hat{b}-\hat{a}^{\dagger}\hat{b}^{\dagger})]$. Under $\hat{U}_{S1}(g)$, the annihilation operators evolve in the Heisenberg picture as \cite{13}
\begin{align}
\hat{U}_{S1}^{\dagger}\hat{a}\hat{U}_{S1} &= \hat{a}\cosh g - \hat{b}^{\dagger}\sinh g, \notag \\
\hat{U}_{S1}^{\dagger}\hat{b}\hat{U}_{S1} &= \hat{b}\cosh g - \hat{a}^{\dagger}\sinh g.
\end{align}

After the first OPA, we apply the non-Gaussian CSPA operation $\hat{O}$ across modes $a$ and $b$,
\begin{equation}
\hat{O} = \cos\theta\,\hat{a}^\dagger + e^{i\phi_s}\sin\theta\,\hat{b}^\dagger,
\end{equation}
where $\theta \in [0, \pi/2]$ sets the relative weight of PA between the two arms and $\phi_s \in [-\pi, \pi)$ is their relative phase. At the boundaries $\theta = 0$ and $\theta = \pi/2$, $\hat{O}$ reduces to localized single-path PA on mode $a$ and mode $b$, respectively.

The unknown phase shift $\phi$ is encoded on mode $a$ via the unitary operator $\hat{U}_\phi = \exp(-i\phi \hat{n}_a)$, with $\hat{n}_a = \hat{a}^\dagger \hat{a}$, while mode $b$ serves as a reference arm. Under $\hat{U}_\phi$, the annihilation operator of mode $a$ transforms as
\begin{equation}
\hat{U}_\phi^\dagger \hat{a} \hat{U}_\phi = \hat{a} e^{-i\phi}.
\end{equation}

To account for internal photon losses, we introduce fictitious beam splitters $\hat{U}_{Ba}$ and $\hat{U}_{Bb}$ with transmissivities $T_a, T_b \in [0,1]$ into the two arms \cite{15,21}, where $T_a = T_b = 1$ corresponds to the ideal lossless case. These beam splitters couple modes $a$ and $b$ to environmental vacuum modes $a_v$ and $b_v$ (with annihilation operators $\hat{a}_v$ and $\hat{b}_v$). The corresponding beam-splitter transformations are
\begin{align}
\hat{U}_{Ba}^{\dagger}\hat{a}\hat{U}_{Ba} &= \sqrt{T_a}\hat{a} + \sqrt{1-T_a}\hat{a}_v, \notag \\
\hat{U}_{Bb}^{\dagger}\hat{b}\hat{U}_{Bb} &= \sqrt{T_b}\hat{b} + \sqrt{1-T_b}\hat{b}_v.
\end{align}

The two modes are then recombined by the second OPA, described by the operator $\hat{U}_{S2}(\xi_2) = \exp(\xi_2^* \hat{a}\hat{b} - \xi_2 \hat{a}^\dagger \hat{b}^\dagger)$ with $\xi_2 = g_2 e^{i\theta_2}$. Adopting the balanced configuration $g_2 = g$ and $\theta_2 - \theta_1 = \pi$ (hence $\theta_2 = \pi$ for $\theta_1 = 0$, so that $\hat{U}_{S2} = \hat{U}_{S1}^\dagger$), the annihilation operators transform in the Heisenberg picture as
\begin{align}
\hat{U}_{S2}^\dagger \hat{a} \hat{U}_{S2} &= \hat{a}\cosh g + \hat{b}^\dagger\sinh g, \notag \\
\hat{U}_{S2}^\dagger \hat{b} \hat{U}_{S2} &= \hat{b}\cosh g + \hat{a}^\dagger\sinh g.
\end{align}

In Fig.~\ref{fig:model}, the loss beam splitters precede the phase shifter, so the unnormalized joint state of the optical and environmental modes is $|\Psi_{\mathrm{un}}\rangle = \hat{U}_{S2}\hat{U}_\phi\hat{U}_{Bb}\hat{U}_{Ba}\hat{O}\hat{U}_{S1}\bigl(|\Psi_{\mathrm{in}}\rangle |0,0\rangle_{a_v b_v}\bigr)$. Because $\hat{O}$ is non-unitary whereas all subsequent operations are unitary, the normalized output state is $|\Psi_{\mathrm{out}}\rangle = \lambda|\Psi_{\mathrm{un}}\rangle$, where the normalization constant $\lambda = \langle\Psi_{\mathrm{un}}|\Psi_{\mathrm{un}}\rangle^{-1/2}$ depends only on the state immediately after $\hat{O}$ and is independent of $\phi$, $T_a$, and $T_b$. In practice, such non-unitary operations rely on probabilistic heralding or post-selection; accordingly, the phase sensitivity evaluated below characterizes the conditional precision per successful state preparation. Finally, homodyne detection is performed on output mode $a$ to extract the phase shift.

\subsection{Analytical method via generating functions}

Due to the non-Gaussian nature of the CSPA operation $\hat{O}$, direct evaluation of high-order operator moments is cumbersome, particularly in the presence of dual-path photon losses. To address this, we employ a generating-function method based on normal ordering. To calculate the required operator expectation values, we introduce the unnormalized state immediately after the CSPA operation and before internal losses, $|\widetilde{\psi}\rangle = \hat{O}\hat{U}_{S1}|\Psi_{\mathrm{in}}\rangle$. Its normally ordered moments are defined as
\begin{equation}
\Omega_{x_1,y_1,x_2,y_2} = \langle\widetilde{\psi}| (\hat{a}^{\dagger})^{x_1}\hat{a}^{y_1} (\hat{b}^{\dagger})^{x_2}\hat{b}^{y_2} |\widetilde{\psi}\rangle.
\label{eq:unnormalized-moments}
\end{equation}
Here, $x_1, y_1, x_2, y_2$ are nonnegative integers specifying the powers of $\hat{a}^{\dagger}$, $\hat{a}$, $\hat{b}^{\dagger}$, and $\hat{b}$, respectively. The normalized pre-loss state is $|\psi\rangle = \lambda|\widetilde{\psi}\rangle$, with the same normalization constant $\lambda = \Omega_{0,0,0,0}^{-1/2}$. The corresponding expectation values are therefore
\begin{equation}
\begin{aligned}
&\langle\psi| (\hat{a}^{\dagger})^{x_1}\hat{a}^{y_1} (\hat{b}^{\dagger})^{x_2}\hat{b}^{y_2} |\psi\rangle
= \lambda^2 \Omega_{x_1,y_1,x_2,y_2}.
\end{aligned}
\label{eq:normalized-moments}
\end{equation}
For example, the internal mean photon numbers in modes $a$ and $b$ are $N_a = \langle\hat{n}_a\rangle = \lambda^2\Omega_{1,1,0,0}$ and $N_b = \langle\hat{n}_b\rangle = \lambda^2\Omega_{0,0,1,1}$ (with $\hat{n}_b = \hat{b}^\dagger\hat{b}$). These moments are evaluated by differentiating an auxiliary generating function, as detailed in Appendix~\ref{app:A}.

\section{Phase Sensitivity with Homodyne Detection}
\label{sec:PhaseSensitivity}

In optical interferometry \cite{a2}, extracting the encoded phase shift requires a concrete readout scheme, such as homodyne \cite{a1,a3,a4}, parity \cite{a5}, or intensity detection \cite{a6}. Here, we consider homodyne detection on output mode $a$, which is experimentally well established and routinely used to characterize photon-added states \cite{a7}. From the linear error-propagation formula \cite{13}, the phase sensitivity (phase uncertainty) is given by
\begin{equation}
\Delta\phi = \frac{\Delta\hat{X}}{\big|\partial\langle\hat{X}\rangle/\partial\phi\big|},
\label{eq:error_propagation}
\end{equation}
where $\hat{X} = (\hat{a}^{\dagger} + \hat{a})/\sqrt{2}$ is the measured quadrature operator of output mode $a$, $\Delta\hat{X} = \sqrt{\langle\hat{X}^{2}\rangle - \langle\hat{X}\rangle^{2}}$ is its standard deviation, and the expectation values are evaluated in the normalized output state $|\Psi_{\mathrm{out}}\rangle$. Throughout this work, a smaller $\Delta\phi$ indicates higher phase-estimation precision. Below, we evaluate $\Delta\phi$ under lossless and symmetric internal-loss conditions and compare the results with the SQL.

\subsection{Ideal case}

In the lossless regime ($T_a = T_b = 1$), the normalized output state immediately before homodyne detection is $|\Psi_{\mathrm{out}}\rangle = \lambda \hat{U}_{S2} \hat{U}_\phi \hat{O} \hat{U}_{S1} |\Psi_{\mathrm{in}}\rangle$. To evaluate the expectation value of an arbitrary output observable $\hat{A}$, we transform $\hat{A}$ back through the unitary operations $\hat{U}_{S2}$ and $\hat{U}_\phi$,
\begin{align}
\label{eq:aout}
\langle \hat{A} \rangle_{\mathrm{out}} &= \langle \Psi_{\mathrm{out}} | \hat{A} | \Psi_{\mathrm{out}} \rangle \notag \\
&= \lambda^2 \langle \Psi_{\mathrm{in}} | \hat{U}_{S1}^\dagger \hat{O}^\dagger
\left( \hat{U}_\phi^\dagger \hat{U}_{S2}^\dagger \hat{A} \hat{U}_{S2} \hat{U}_\phi \right) \notag \\
&\quad \times \hat{O} \hat{U}_{S1} | \Psi_{\mathrm{in}} \rangle.
\end{align}

Eq.~(\ref{eq:aout}) expresses the output expectation values in terms of normally ordered moments of the state prepared immediately after the CSPA operation. In Appendix~\ref{app:A}, Eq.~(A1) defines these moments, and Eq.~(A2) gives the differentiation formula used to calculate them. In Appendix~\ref{app:B}, Eqs.~(B1), (B2), and (B3) give the homodyne signal $\langle\hat{X}\rangle$, its phase derivative $\partial\langle\hat{X}\rangle/\partial\phi$, and the second moment $\langle\hat{X}^2\rangle$, respectively. Setting the symmetric transmissivity $T_a = T_b = T = 1$ in Appendix~\ref{app:B} and substituting the resulting expressions into Eq.~(\ref{eq:error_propagation}) yields the lossless homodyne phase uncertainty $\Delta\phi$ for specified parameter values.

In our work, unless stated otherwise (as in Fig.~\ref{fig:7}), we minimize the phase sensitivity over the working phase $\phi$ and denote the resulting optimal sensitivity by $\Delta\phi$ for brevity. For a fair comparison, we fix the parametric gain at $g=1$ and the coherent amplitude at $\alpha=1$, using the standard Gaussian SU(1,1) interferometer as a baseline. The optimal superposition parameters $(\theta, \phi_s)$ are obtained via numerical optimization over $\theta \in [0, \pi/2]$ and $\phi_s \in [-\pi, \pi)$.

\begin{figure}[tph]
\centering
\includegraphics[width=0.85\columnwidth]{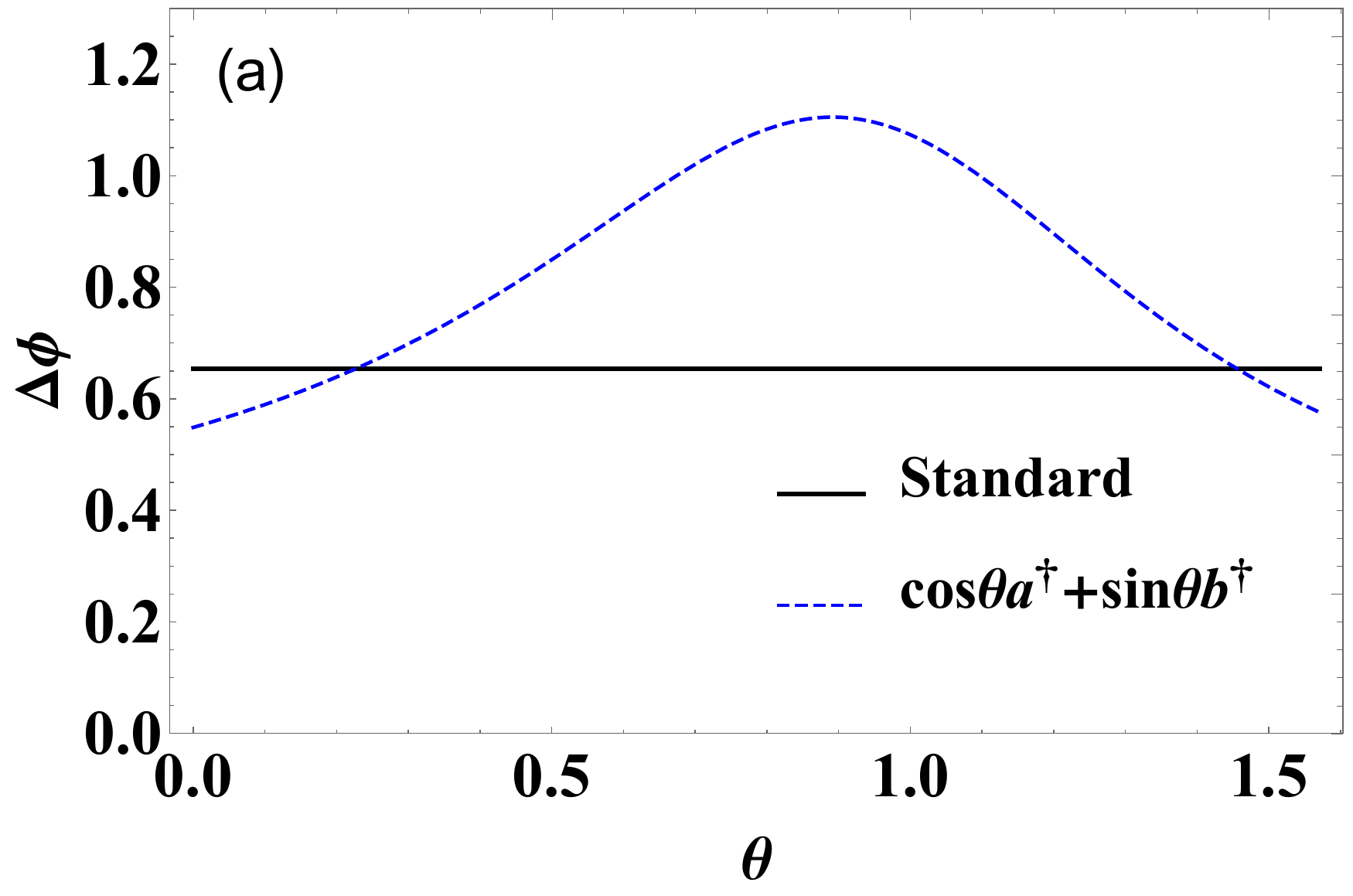}\\[4pt]
\includegraphics[width=0.85\columnwidth]{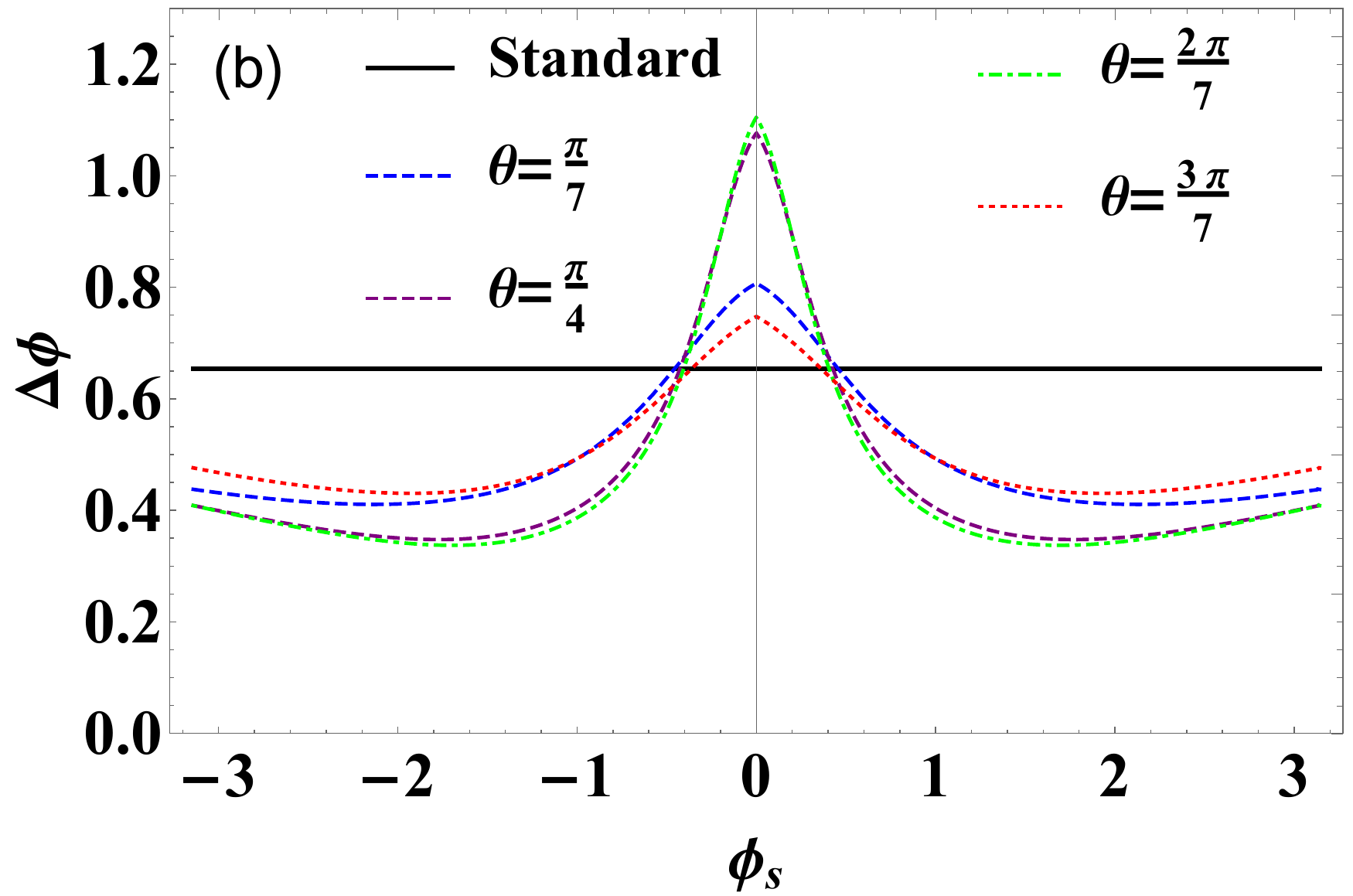}
\caption{Optimal phase sensitivity $\Delta\phi$ in the ideal lossless case ($T_a = T_b = 1$, $g = 1$, $\alpha = 1$). The black solid lines represent the standard SU(1,1) interferometer baseline, while the colored curves denote the CSPA-enhanced scheme. (a) $\Delta\phi$ versus the weight angle $\theta$ for fixed $\phi_s = 0$. (b) $\Delta\phi$ versus the relative phase $\phi_s$ for several values of $\theta$.}
\label{fig:2}
\end{figure}

Fig.~\ref{fig:2}(a) shows the optimal phase sensitivity $\Delta\phi$ as a function of the weight angle $\theta$ at fixed $\phi_s = 0$. At the boundaries ($\theta = 0$ and $\theta = \pi/2$), the operation reduces to localized single-path PA on mode $a$ and mode $b$, respectively, where $\Delta\phi$ lies slightly below the standard SU(1,1) baseline. For intermediate weights, however, $\Delta\phi$ rises above the baseline and reaches a peak, indicating that simply distributing photon addition across both arms without phase control degrades performance. Fig.~\ref{fig:2}(b) displays the periodic dependence of $\Delta\phi$ on the relative phase $\phi_s$ for several weight angles $\theta$. For each $\theta$ shown, $\Delta\phi$ peaks at $\phi_s = 0$ and drops well below the standard SU(1,1) baseline (as well as the single-path PA limits) as $\phi_s$ is tuned away from zero, demonstrating that tunable quantum interference between the two addition pathways is essential for enhancing phase sensitivity.

\begin{figure}[tph]
\centering
\includegraphics[height=0.78\columnwidth]{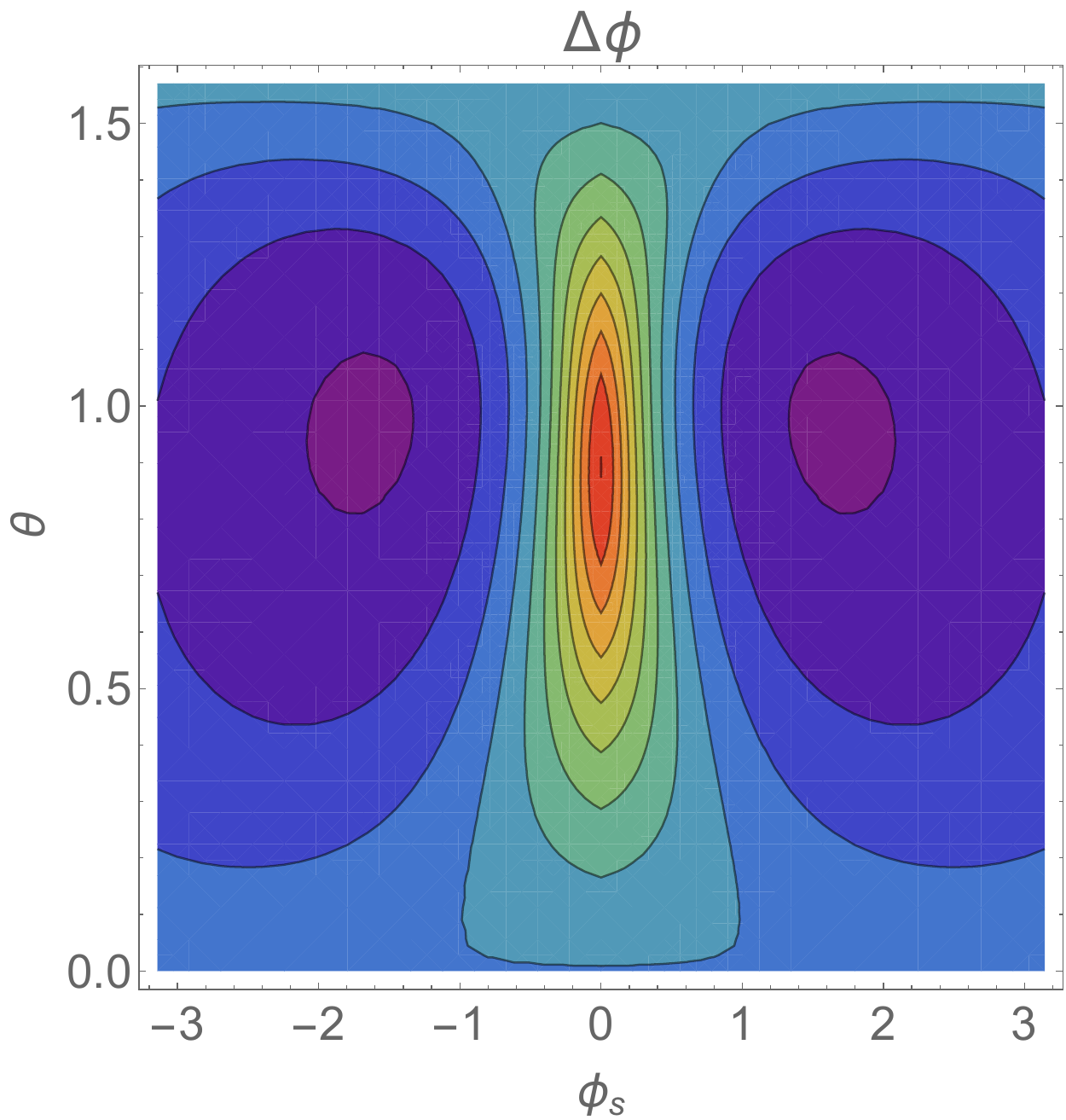}\hspace{0.02\columnwidth}%
\includegraphics[height=0.78\columnwidth]{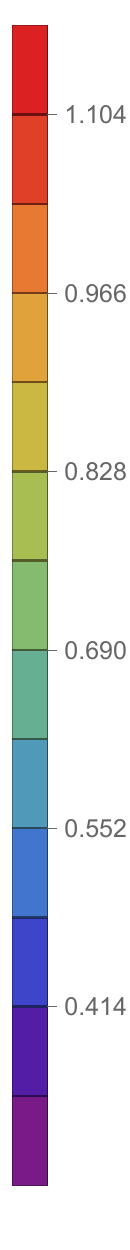}
\caption{Contour plot of the optimal phase sensitivity $\Delta\phi$ as a function of the superposition weight angle $\theta$ and the relative phase $\phi_s$ in the ideal lossless scenario ($T_a = T_b = 1$, $g = 1$, $\alpha = 1$). The color bar on the right indicates the values of $\Delta\phi$.}
\label{fig:3}
\end{figure}

Fig.~\ref{fig:3} shows a contour plot of $\Delta\phi$ across the $(\theta, \phi_s)$ parameter space. At the horizontal boundaries ($\theta = 0$ and $\theta = \pi/2$), the operation reduces to localized single-path PA, and the dependence on the relative phase $\phi_s$ vanishes. In the nonlocal intermediate regime [$\theta \in (0, \pi/2)$], quantum interference between the two addition pathways is governed by $\phi_s$: a pronounced ridge of degraded sensitivity appears along $\phi_s = 0$, whereas two symmetric minima (the innermost magenta-purple regions) emerge around intermediate weights ($\theta \approx 0.3\pi$) and relative phases near $\phi_s = \pm\pi/2$. Thus, jointly tuning $\theta$ and $\phi_s$ controls the interference cross terms between the two addition pathways and enables CSPA to substantially outperform both localized single-path PAs.

\begin{figure}[tph]
\centering
\includegraphics[width=0.85\columnwidth]{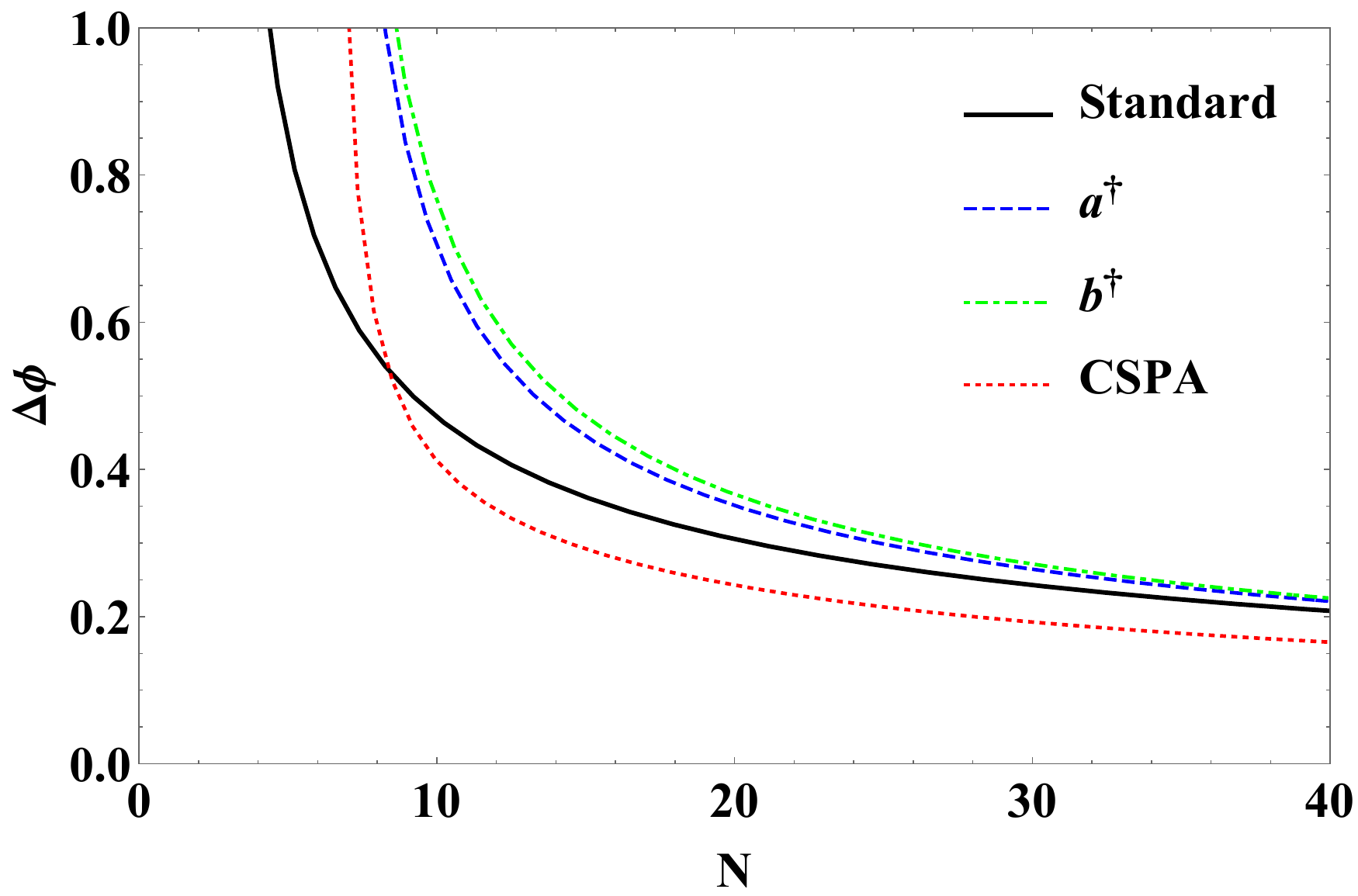}
\caption{Optimal phase sensitivity $\Delta\phi$ versus the total internal mean photon number $N$ in the lossless case ($T_a = T_b = 1$, $g = 1$), with the coherent amplitude $\alpha$ adjusted separately for each scheme to match $N$. The black solid line represents the standard SU(1,1) interferometer baseline. The blue dashed and green dash-dotted lines correspond to localized single-path PA on mode $a$ and mode $b$, respectively. The red dotted line denotes the CSPA scheme, where $(\theta, \phi_s)$ are numerically optimized at each $N$ over $\theta \in [0, \pi/2]$ and $\phi_s \in [-\pi, \pi)$.}
\label{fig:4}
\end{figure}

Fig.~\ref{fig:4} compares the optimal phase sensitivity $\Delta\phi$ of the four schemes at the same total internal mean photon number $N$, with $g=1$ fixed and the input amplitude $\alpha$ adjusted separately for each scheme to match $N$. Here, $N$ is the conditional total mean photon number in the two internal arms before any photon loss; for the CSPA scheme (including its localized single-path PA limits at $\theta = 0$ and $\pi/2$), it is given by
\begin{equation}
\label{eq:N}
N = \lambda^2 \langle \Psi_{\mathrm{in}} | \hat{U}_{S1}^\dagger \hat{O}^\dagger \left( \hat{a}^\dagger \hat{a} + \hat{b}^\dagger \hat{b} \right) \hat{O} \hat{U}_{S1} | \Psi_{\mathrm{in}} \rangle.
\end{equation}

As shown in Fig.~\ref{fig:4}, at a fixed total internal mean photon number $N$, localized single-path PA yields larger values of $\Delta\phi$, and hence lower precision, than the standard SU(1,1) interferometer across the entire plotted range. Thus, under an equal internal photon budget, localized PA without inter-path phase control does not improve upon the standard Gaussian scheme. In contrast, the optimized CSPA scheme consistently outperforms both localized single-path PAs and, in the relatively large photon-number regime ($N > 8$), achieves substantially better phase sensitivity than the standard SU(1,1) baseline by exploiting tunable interference between the two addition pathways.

\begin{figure}[tph]
\centering
\includegraphics[width=0.85\columnwidth]{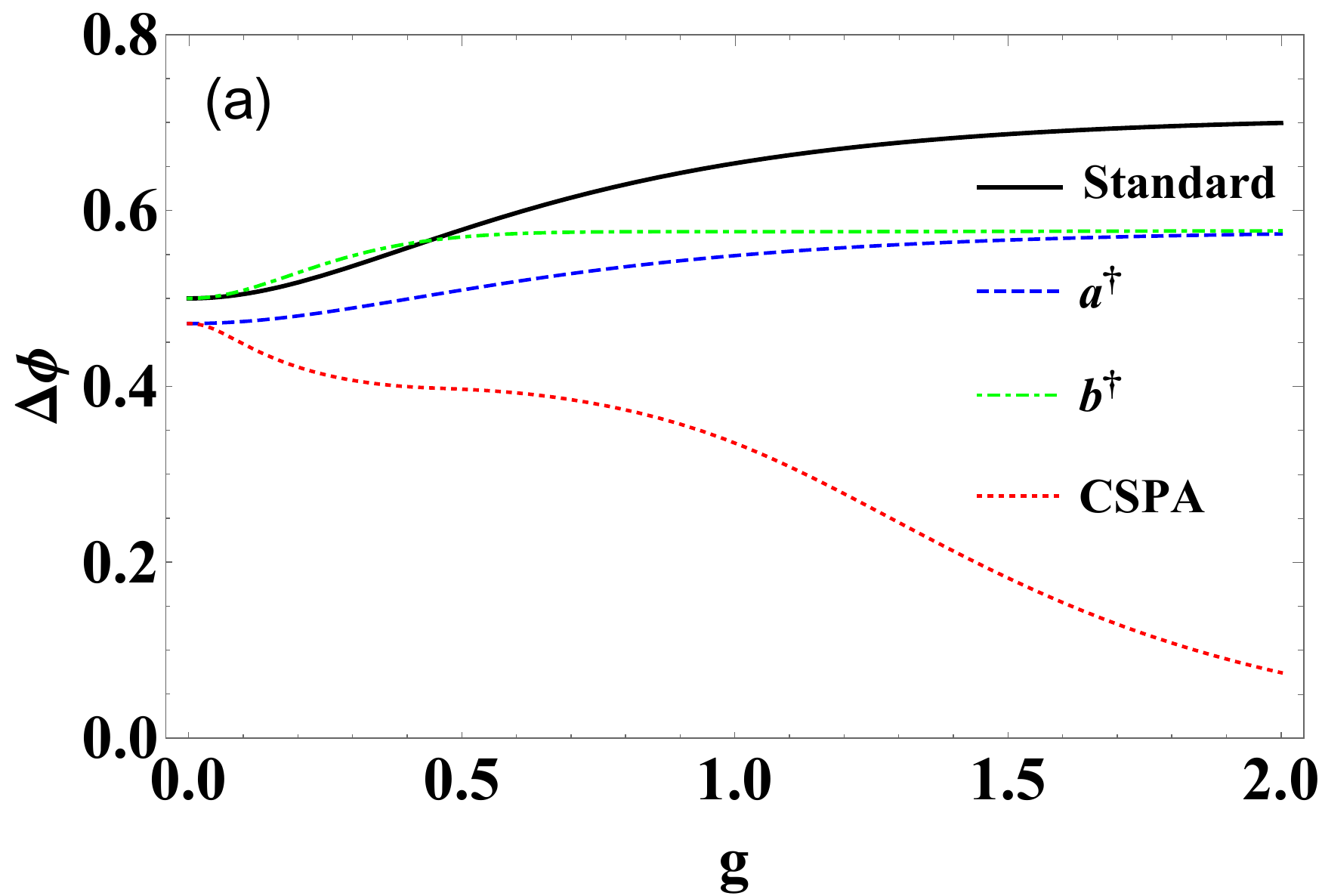}\\[4pt]
\includegraphics[width=0.85\columnwidth]{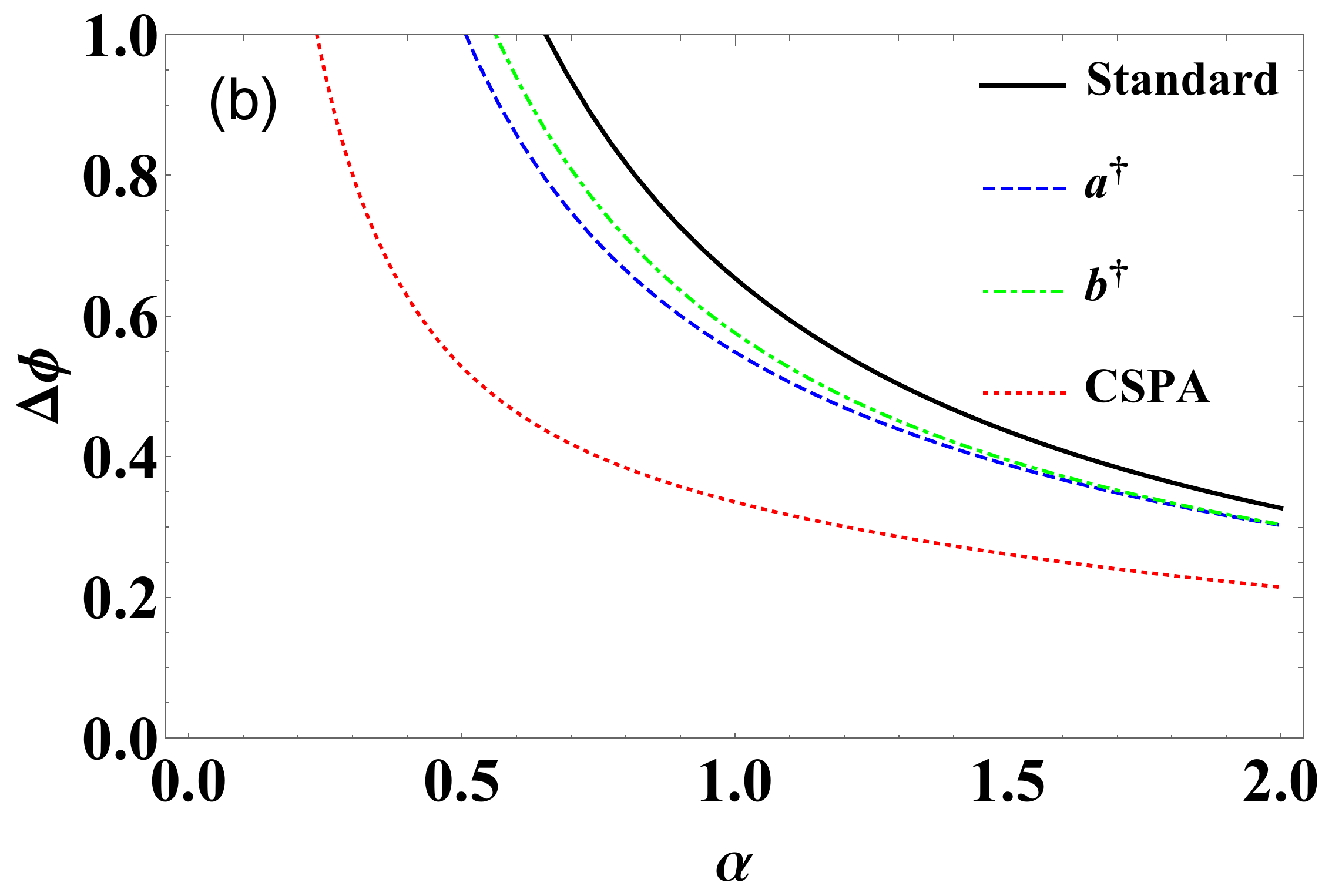}
\caption{Optimal phase sensitivity $\Delta\phi$ in the lossless case ($T_a = T_b = 1$) as a function of the system driving parameters. (a) $\Delta\phi$ versus the parametric gain $g$ for fixed coherent amplitude $\alpha = 1$. (b) $\Delta\phi$ versus the coherent amplitude $\alpha$ for fixed parametric gain $g = 1$.}
\label{fig:5}
\end{figure}

Fig.~\ref{fig:5} compares the optimal phase sensitivity $\Delta\phi$ versus the parametric gain $g$ and the coherent amplitude $\alpha$. At $\alpha = 1$ [Fig.~\ref{fig:5}(a)], $\Delta\phi$ rises monotonically with $g$ for the standard SU(1,1) baseline; relative to this baseline, single-path PA on mode $a$ ($\hat{a}^\dagger$) lowers $\Delta\phi$ across all $g$, whereas single-path PA on mode $b$ ($\hat{b}^\dagger$) is slightly inferior at small gain ($g \lesssim 0.45$) and improves only at larger $g$. In contrast, $\Delta\phi$ for the optimized CSPA decreases monotonically with $g$, steadily widening its advantage. At $g = 1$ [Fig.~\ref{fig:5}(b)], $\Delta\phi$ decreases monotonically with $\alpha$ for all schemes; both single-path PAs yield modest improvements over the baseline ($\hat{a}^\dagger$ slightly outperforming $\hat{b}^\dagger$ at smaller $\alpha$ before nearly merging), while CSPA achieves a markedly greater improvement throughout.

\subsection{Lossy case}

In realistic optical interferometers, internal photon losses along both arms inevitably degrade phase-estimation precision. To evaluate the robustness of our scheme against internal dissipation, we consider symmetric losses with equal fictitious beam-splitter transmissivities $T_a = T_b = T \in [0, 1]$, while keeping $g = 1$ and $\alpha = 1$. Setting $T_a = T_b = T$ in Eqs.~(B1)--(B3) of Appendix~\ref{app:B} and substituting the resulting moments into Eq.~(\ref{eq:error_propagation}) yields the homodyne phase sensitivity $\Delta\phi$ in the presence of symmetric internal losses. As in the lossless case, $\Delta\phi$ is minimized over the working phase $\phi$, and $(\theta, \phi_s)$ are numerically optimized at each $T$ for the CSPA scheme.

\begin{figure}[tph]
\centering
\includegraphics[width=0.85\columnwidth]{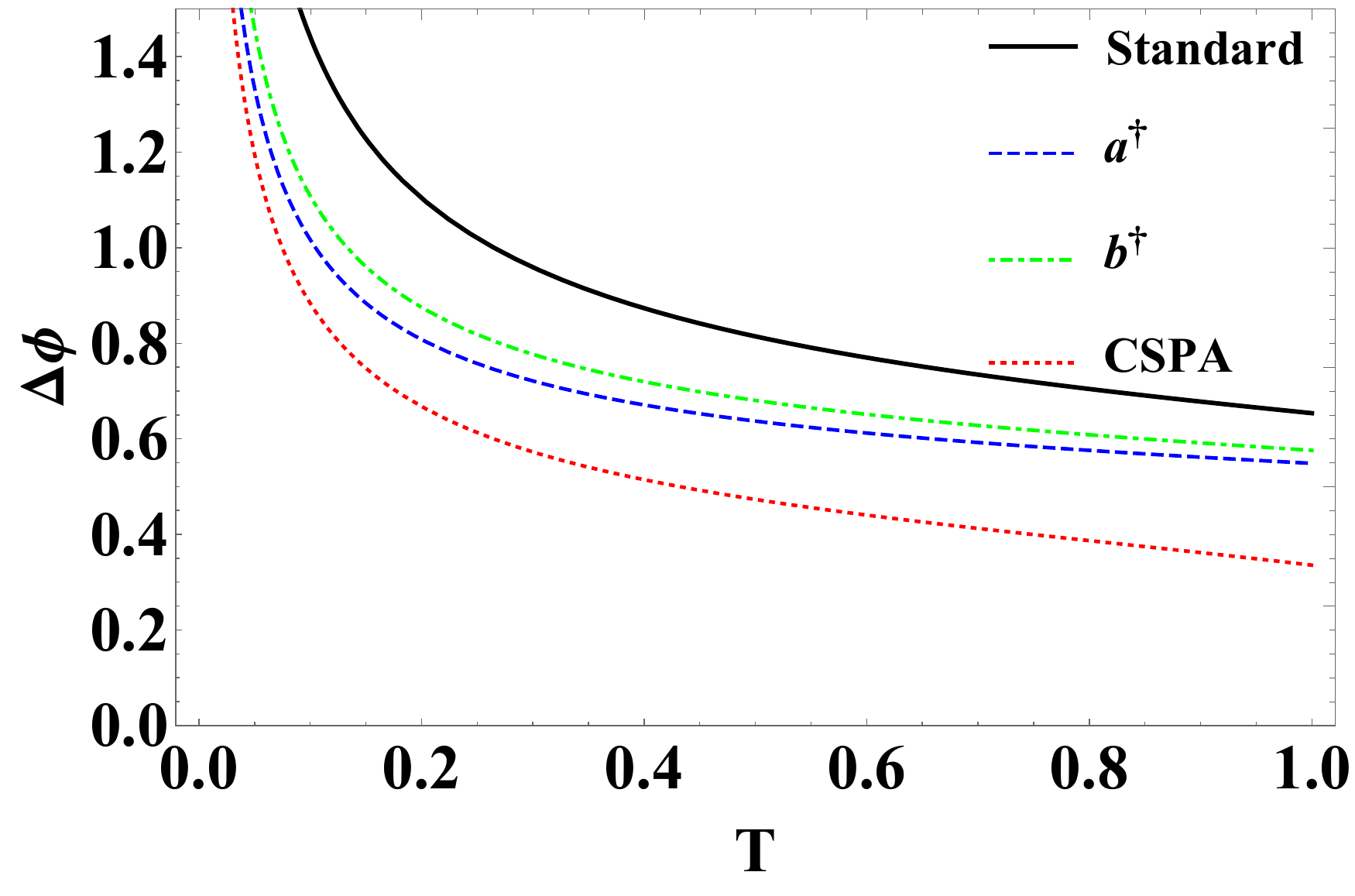}
\caption{Optimal phase sensitivity $\Delta\phi$ versus the fictitious beam-splitter transmissivity $T$ under symmetric internal photon losses ($T_a = T_b = T$, $g = 1$, $\alpha = 1$). The black solid line represents the standard SU(1,1) interferometer baseline. The blue dashed and green dash-dotted lines correspond to localized single-path PA on mode $a$ ($\hat{a}^\dagger$) and mode $b$ ($\hat{b}^\dagger$), respectively. The red dotted line denotes the optimized CSPA scheme.}
\label{fig:6}
\end{figure}

Fig.~\ref{fig:6} illustrates the optimal phase sensitivity $\Delta\phi$ as a function of the beam-splitter transmissivity $T$, where $T = 1$ corresponds to the lossless limit and decreasing $T$ indicates stronger internal photon loss. As $T$ decreases, $\Delta\phi$ rises monotonically for all four schemes owing to the coupling of environmental vacuum noise. Compared with the standard SU(1,1) baseline, both localized single-path PAs slightly mitigate the precision degradation, but their improvement remains modest across the lossy regime. In contrast, the optimized CSPA scheme consistently maintains the lowest $\Delta\phi$ (i.e., the optimal phase sensitivity) across the entire loss region. Physically, this loss resilience arises from coherent protection of the non-Gaussian state: by dynamically and jointly adjusting the weight angle $\theta$ and relative phase $\phi_s$, the CSPA operation regulates quantum interference between the two addition pathways to resist vacuum-noise degradation, thereby preserving the metrological advantage derived from nonlocal intermode correlations even in dissipative environments.

\subsection{Comparison with the SQL}

\begin{figure}[tph]
\centering
\includegraphics[width=0.85\columnwidth]{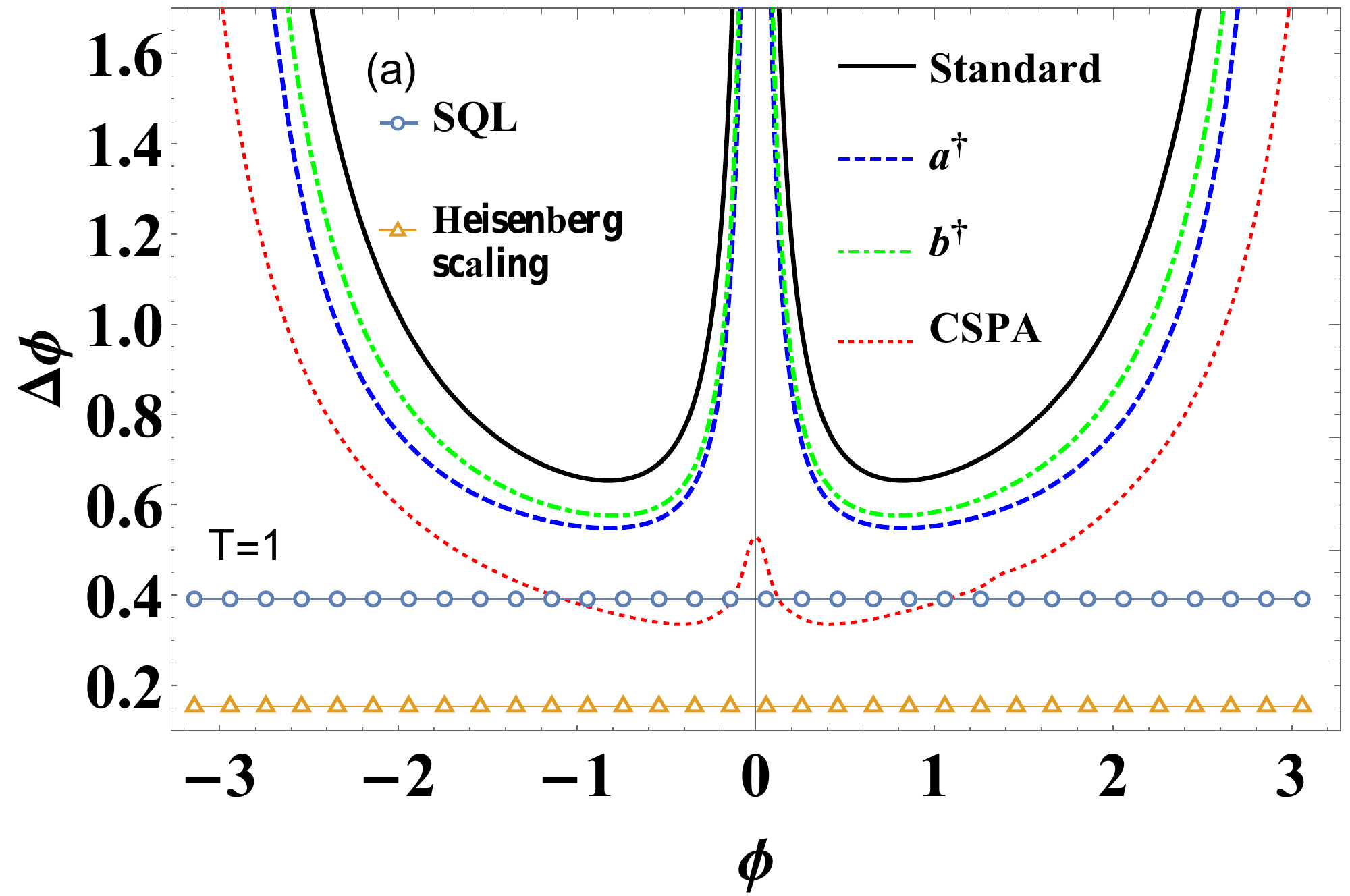}\\[4pt]
\includegraphics[width=0.85\columnwidth]{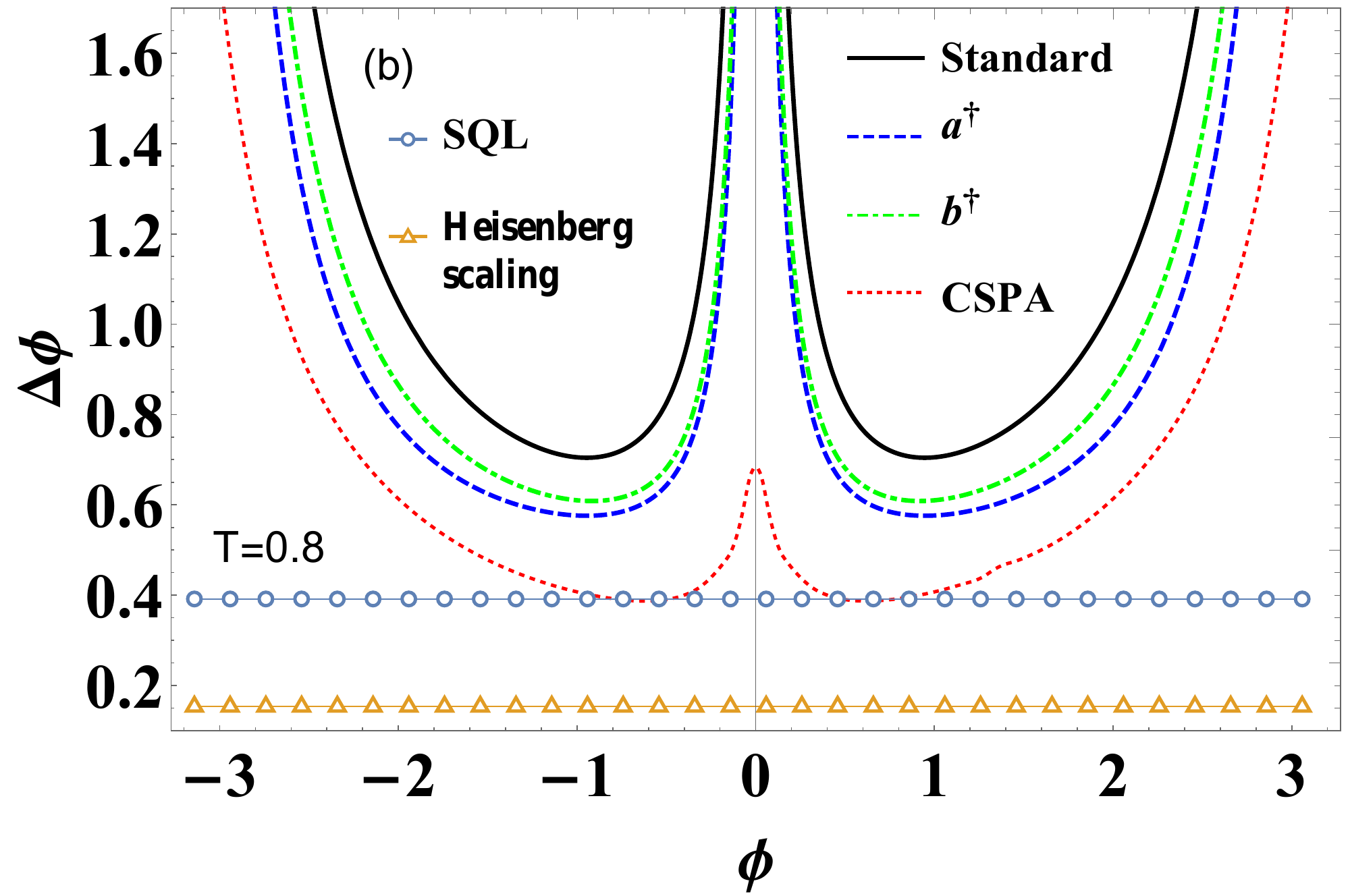}
\caption{Phase sensitivity $\Delta\phi$ versus the estimated phase $\phi$ in comparison with the SQL ($\Delta\phi_{\mathrm{SQL}} = 1/\sqrt{N}$) and the Heisenberg scaling ($\Delta\phi_{\mathrm{HL}} = 1/N$). (a) Ideal lossless case ($T_a = T_b = T = 1$). (b) Lossy case ($T_a = T_b = T = 0.8$, corresponding to 20\% internal photon loss).}
\label{fig:7}
\end{figure}

We compare the homodyne phase sensitivity with the SQL ($\Delta\phi_{\mathrm{SQL}}=1/\sqrt{N}$) and a reference curve with Heisenberg scaling ($\Delta\phi_{\mathrm{HL}}=1/N$). Here, $N$ is the conditional total mean photon number inside the interferometer immediately before the second OPA (and prior to internal losses) [Eq.~(\ref{eq:N})], which is evaluated via the generating-function formalism of Sec.~II\,B as $N = \lambda^2 (\Omega_{1,1,0,0} + \Omega_{0,0,1,1})$. Fixing $g = 1$ and $\alpha = 1$, Fig.~\ref{fig:7} plots $\Delta\phi$ as a function of the estimated phase $\phi$ alongside the corresponding SQL and Heisenberg scaling curves, where $(\theta, \phi_s)$ are numerically optimized for the CSPA scheme.

As shown in Fig.~\ref{fig:7}(a), in the lossless case ($T = 1$), both localized single-path PAs substantially improve the phase sensitivity over the standard SU(1,1) baseline, yet neither beats the SQL. By contrast, the optimized CSPA scheme surpasses the SQL within the optimal phase-sensing region. At $T = 0.8$ [Fig.~\ref{fig:7}(b)], the sensitivity of all schemes degrades, yet the optimized CSPA scheme still surpasses the SQL under 20\% internal loss. Such performance that surpasses the SQL demonstrates that tunable quantum interference between the two PA pathways converts nonlocal intermode correlations into a loss-resilient metrological advantage.

\section{Quantum Fisher Information}
\label{sec:QFI}

Whereas homodyne detection reflects a specific readout strategy, the QFI quantifies the ultimate phase-estimation precision permitted by quantum mechanics across all physically permissible measurements. Below, we evaluate the QFI of the CSPA-enhanced SU(1,1) interferometer under both ideal lossless and internal-loss conditions.

\subsection{Ideal case}

In the lossless case, the state prior to phase encoding remains pure, so the QFI is independent of $\phi$ and determined solely by the photon-number variance of mode $a$,
\begin{equation}
\label{eq:QFI_pure}
F_{\mathrm{ideal}} = 4\langle\Delta^2\hat{n}_a\rangle = 4\bigl(\langle\hat{n}_a^2\rangle - \langle\hat{n}_a\rangle^2\bigr).
\end{equation}
Its explicit expression in terms of the normally ordered moments $\Omega_{x_1,y_1,x_2,y_2}$ is derived in Appendix~\ref{app:C}.

\begin{figure}[tph]
\centering
\includegraphics[height=0.78\columnwidth]{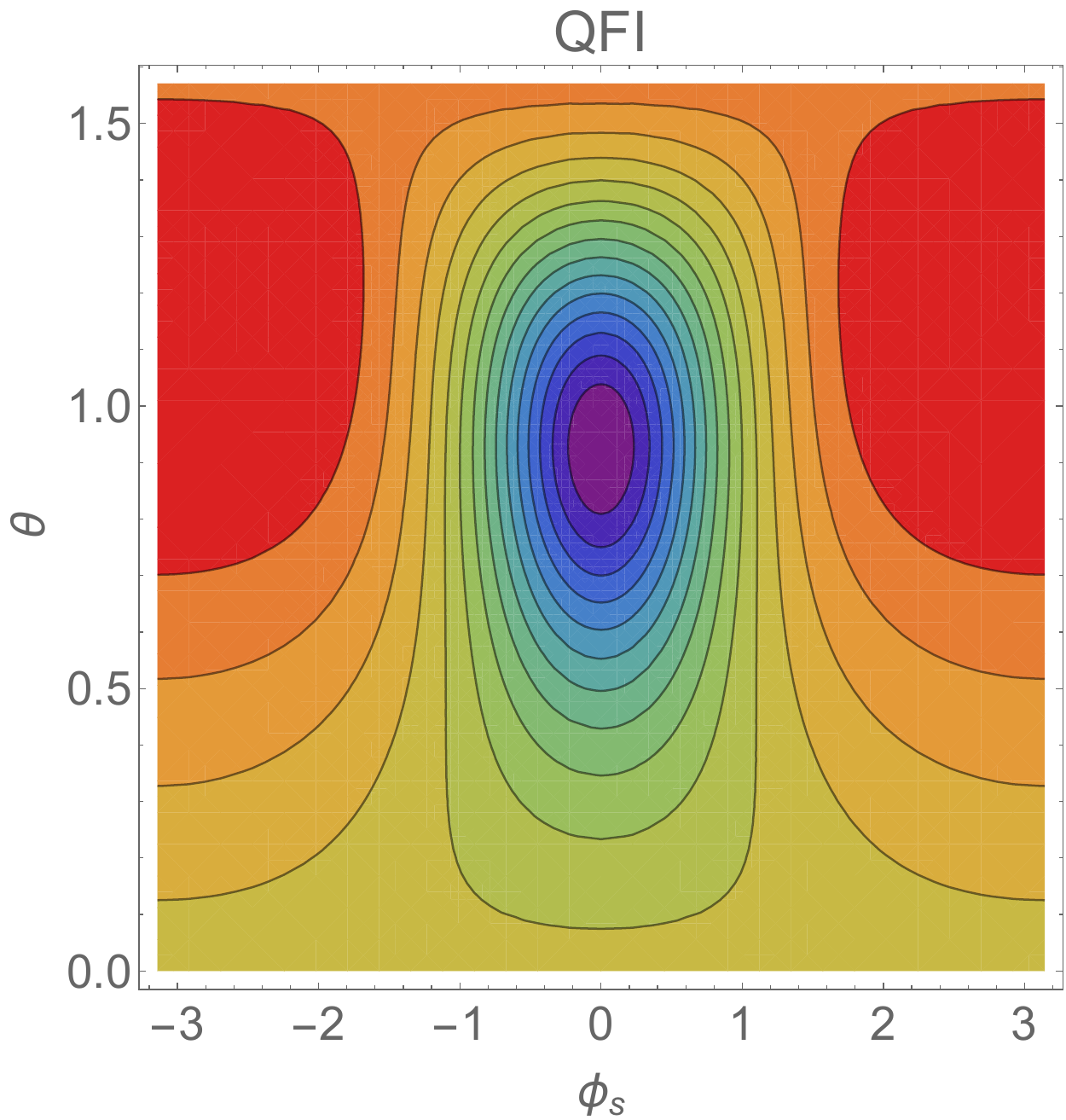}\hspace{0.02\columnwidth}%
\includegraphics[height=0.78\columnwidth]{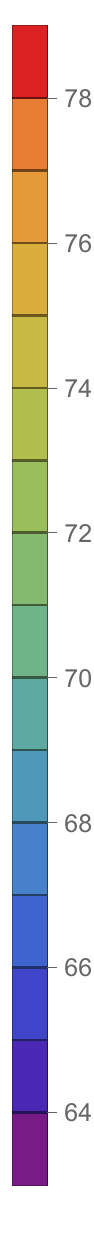}
\caption{Contour plot of the lossless QFI $F_{\mathrm{ideal}}$ versus $\theta$ and $\phi_s$ ($g = 1$, $\alpha = 1$). The color bar on the right indicates the values of $F_{\mathrm{ideal}}$.}
\label{fig:8}
\end{figure}

Fig.~\ref{fig:8} shows the contour plot of $F_{\mathrm{ideal}}$ across the $(\theta, \phi_s)$ plane. At the boundaries ($\theta = 0$ and $\pi/2$), $F_{\mathrm{ideal}}$ is independent of $\phi_s$, whereas strong phase modulation emerges at intermediate weights. Specifically, the maxima (red regions) lie near $\phi_s = \pm\pi$, while the minima (magenta-purple regions) cluster near $\phi_s = 0$. Unlike the homodyne sensitivity in Fig.~\ref{fig:3} (optimized near $\phi_s = \pm\pi/2$), $F_{\mathrm{ideal}}$ peaks near $\phi_s = \pm\pi$ because constructive interference between the two PA pathways maximizes $\langle\Delta^2\hat{n}_a\rangle$ in Eq.~(\ref{eq:QFI_pure}).

\begin{figure}[tph]
\centering
\includegraphics[width=0.85\columnwidth]{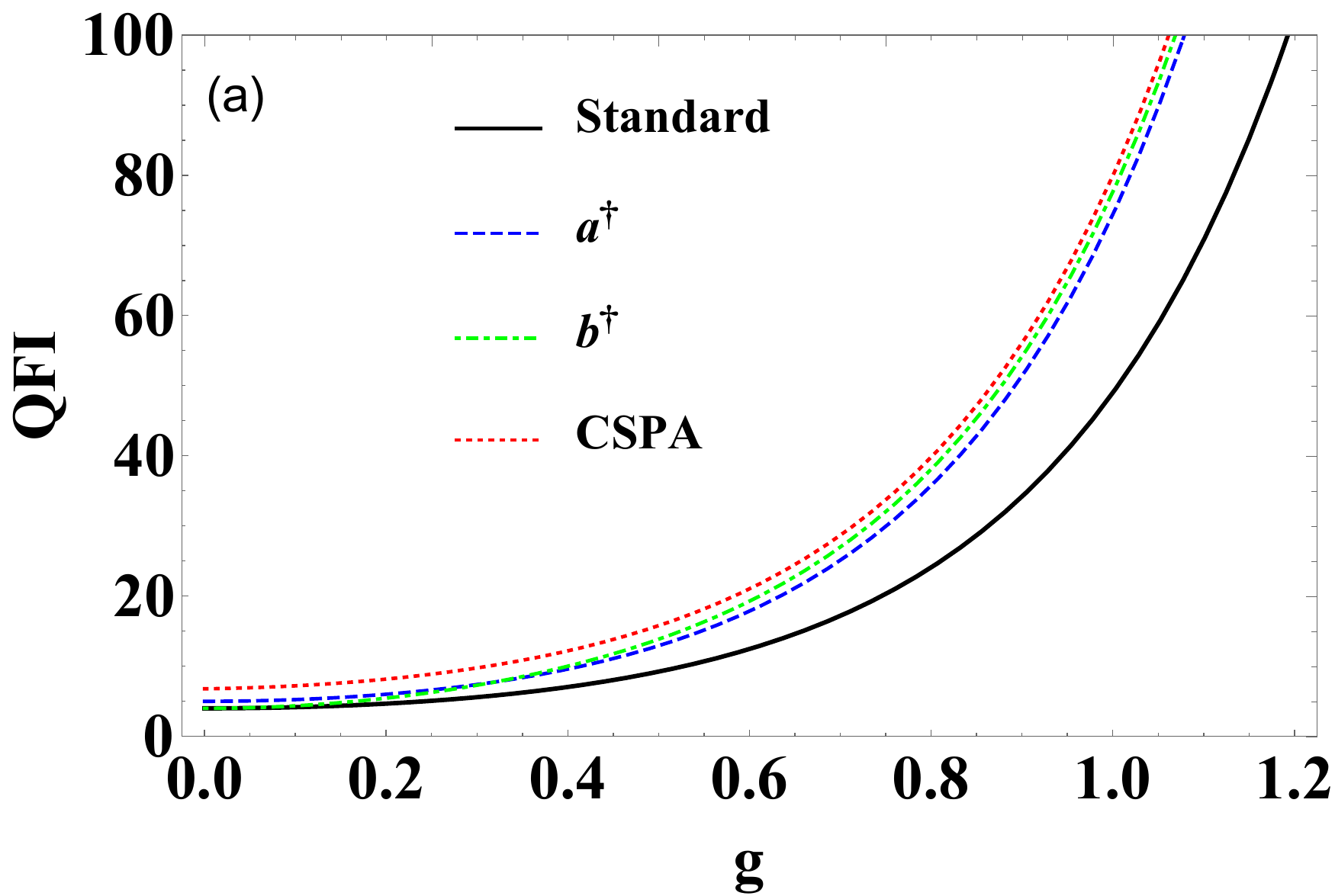}\\[4pt]
\includegraphics[width=0.85\columnwidth]{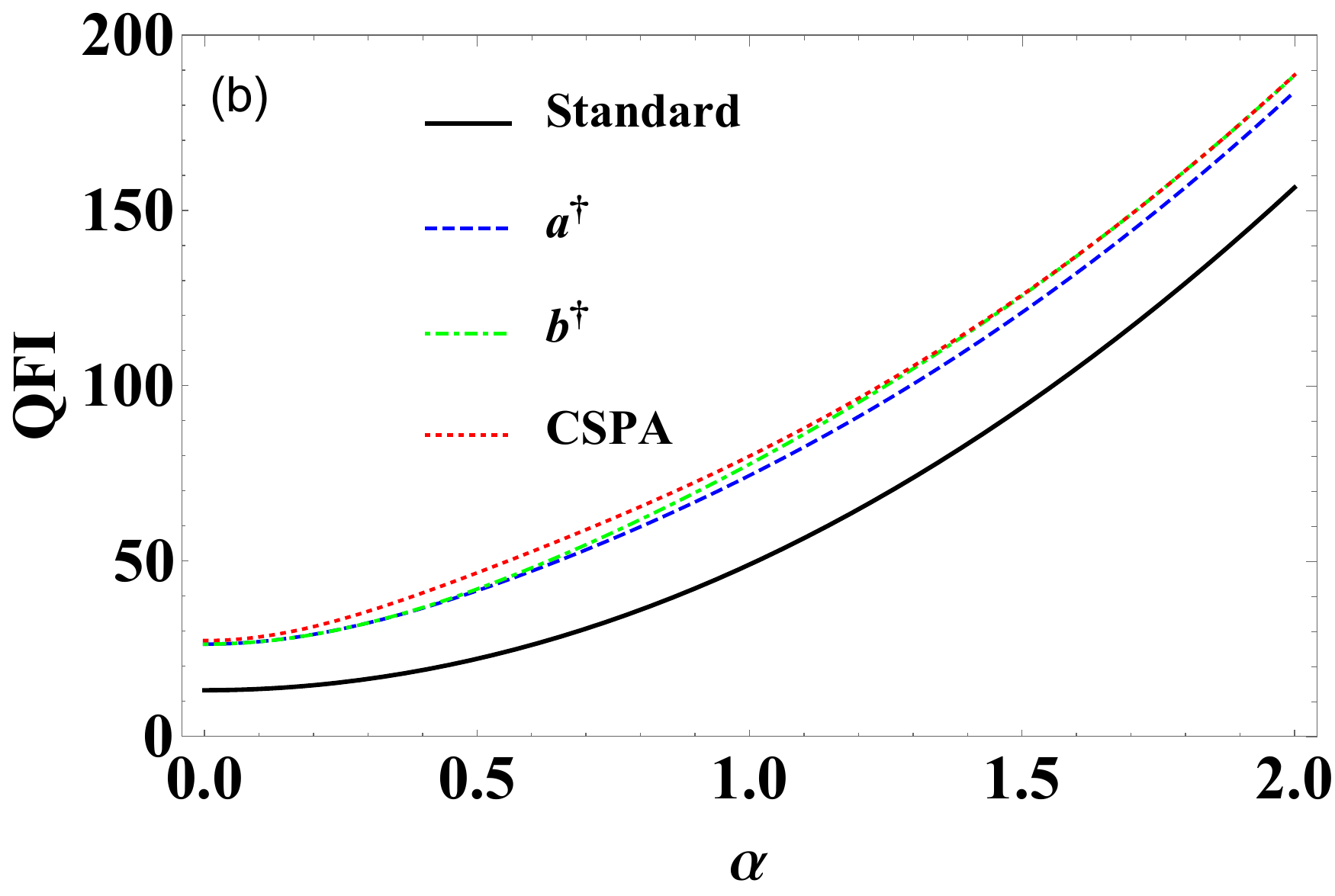}
\caption{Lossless QFI $F_{\mathrm{ideal}}$ versus (a) the parametric gain $g$ ($\alpha = 1$) and (b) the coherent amplitude $\alpha$ ($g = 1$).}
\label{fig:9}
\end{figure}

Fig.~\ref{fig:9} shows $F_{\mathrm{ideal}}$ versus $g$ and $\alpha$. As either driving parameter increases, $F_{\mathrm{ideal}}$ increases monotonically for all schemes, with all PA-based schemes surpassing the standard SU(1,1) baseline. Across both parameter ranges, the optimized CSPA scheme consistently outperforms localized single-path PAs.

For $\nu$ independent repetitions, $F_{\mathrm{ideal}}$ sets a measurement-independent lower bound on the phase uncertainty of any locally unbiased estimator via the QCRB \cite{a9,a10},
\begin{equation}
\label{eq:QCRB}
\Delta\phi \geq \Delta\phi_{\mathrm{QCRB}} = \frac{1}{\sqrt{\nu F_{\mathrm{ideal}}}},
\end{equation}
where we set $\nu = 1$.

\begin{figure}[tph]
\centering
\includegraphics[width=0.85\columnwidth]{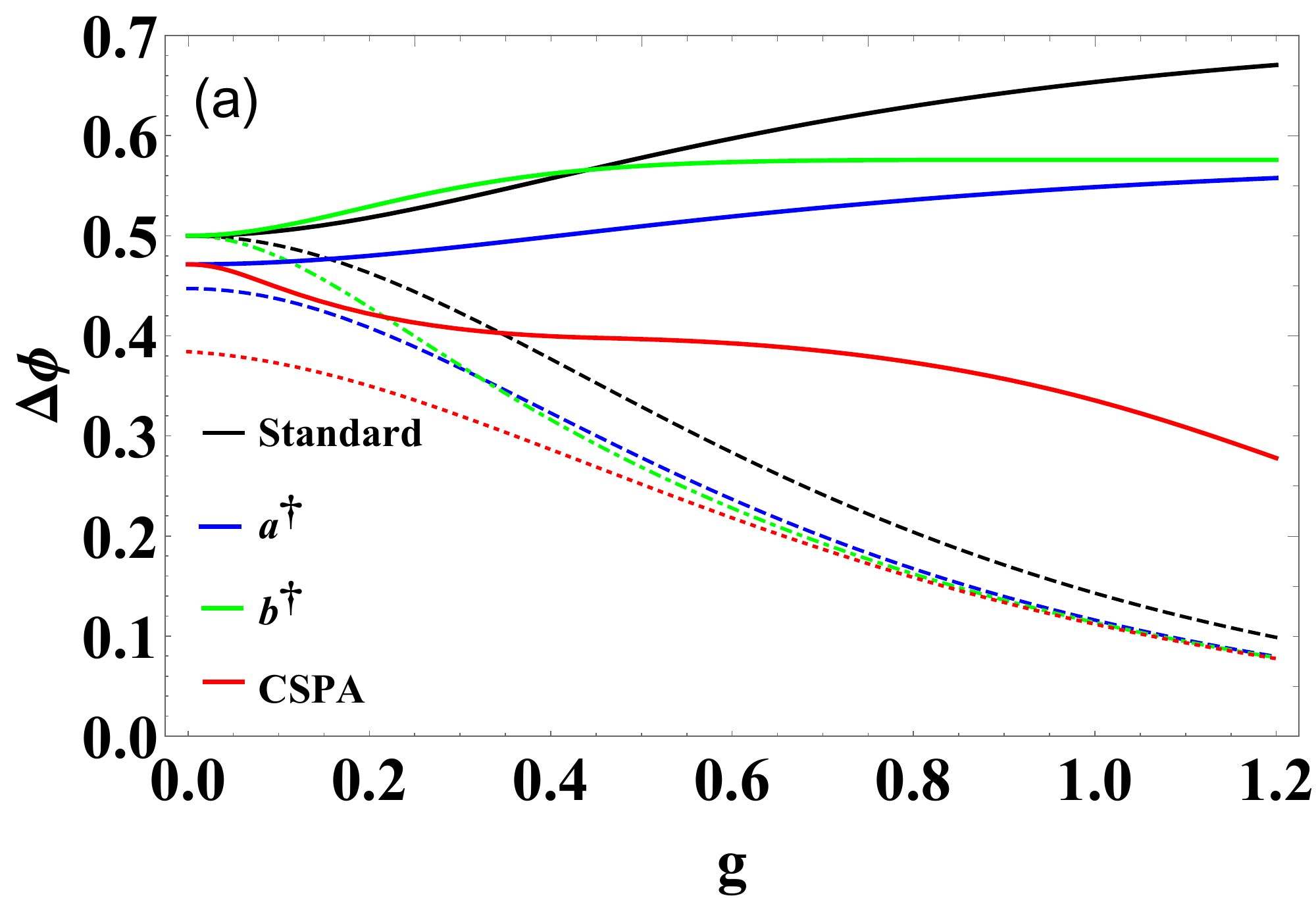}\\[4pt]
\includegraphics[width=0.85\columnwidth]{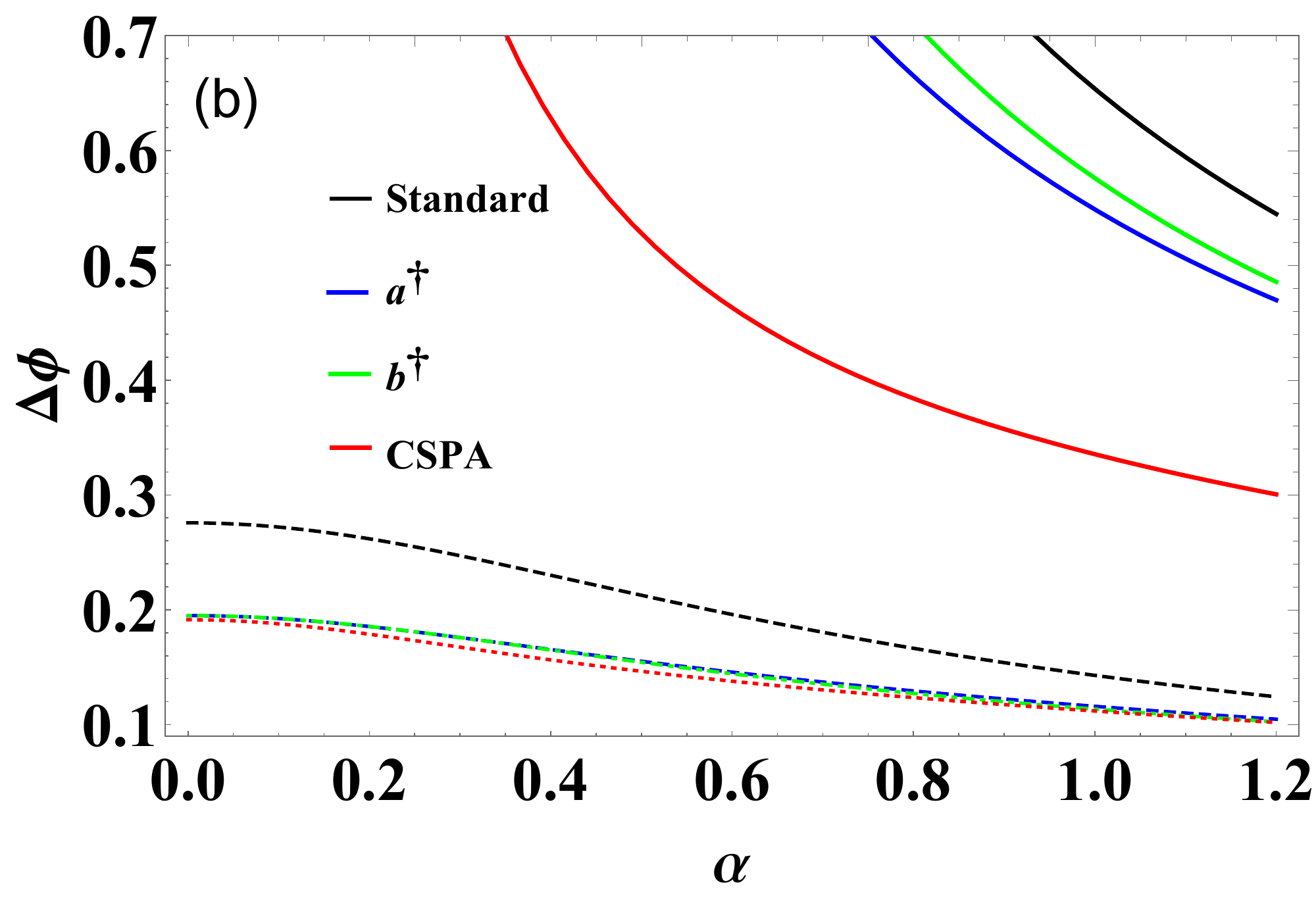}
\caption{Comparison of the optimized homodyne phase sensitivity $\Delta\phi$ (solid curves) and the QCRB $\Delta\phi_{\mathrm{QCRB}}$ (dashed curves) in the lossless case versus (a) $g$ ($\alpha = 1$) and (b) $\alpha$ ($g = 1$). For CSPA, $(\theta, \phi_s)$ are optimized separately at each point to minimize $\Delta\phi$ and to maximize $F_{\mathrm{ideal}}$.}
\label{fig:10}
\end{figure}

Fig.~\ref{fig:10} compares the homodyne phase uncertainty with the QCRB. At $\alpha = 1$ [Fig.~\ref{fig:10}(a)], the QCRB decreases with $g$ for all schemes, whereas the homodyne uncertainty increases for the standard SU(1,1) interferometer and localized single-path PAs, widening their gap to the QCRB. By contrast, CSPA is the only scheme whose homodyne uncertainty decreases alongside the QCRB, keeping $\Delta\phi$ much closer to the QCRB as $g$ increases. At $g = 1$ [Fig.~\ref{fig:10}(b)], increasing $\alpha$ lowers both metrics for all schemes, and CSPA remains substantially closer to the QCRB across the entire plotted range. Thus, beyond achieving the lowest QCRB, CSPA markedly narrows the gap between homodyne detection and the QCRB, converting the probe state's QFI into practical homodyne precision far more effectively.

\subsection{Lossy case}

\begin{figure}[tph]
\centering
\includegraphics[width=0.95\columnwidth]{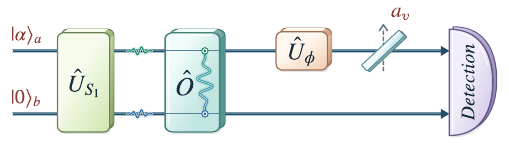}
\caption{Schematic diagram of the photon losses on mode $a$. The two input
ports are a coherent state $|\alpha\rangle_a$ and a vacuum state $%
|0\rangle_b$. Mode $a_v$ (annihilation operator $\hat{a}_v$) is the environmental vacuum mode. $\hat{U}_\phi$ is the phase shifter.}
\label{fig:11}
\end{figure}

To evaluate the precision limit under internal dissipation, we consider photon loss in the phase-sensing arm $a$ at loss rate $\eta = 1 - T \in [0, 1]$ (Fig.~\ref{fig:11}). Since the second OPA $\hat{U}_{S2}$ is a $\phi$-independent unitary operation, the QFI is determined entirely by the state prior to $\hat{U}_{S2}$. For a fixed probe state, additional phase-independent loss in arm $b$ cannot increase the QFI; therefore, the single-arm-loss result provides an upper bound on the two-arm-loss QFI.

Under such dissipative conditions, the QFI can be bounded using an equivalent purification framework. By introducing phase-dependent Kraus operators \cite{a8}, the analytical upper bound of the QFI under a photon loss rate $\eta$ is derived as \cite{14}
\begin{equation}
\label{eq:FL_loss}
F_L(\eta) = \frac{4 (1-\eta) F_{\mathrm{ideal}} \langle \hat{n}_a \rangle}{%
\eta F_{\mathrm{ideal}} + 4 (1-\eta) \langle \hat{n}_a \rangle},
\end{equation}
where $\langle \hat{n}_a \rangle = \lambda^2 \Omega_{1,1,0,0}$. The detailed derivation is provided in Appendix~\ref{app:C}. Eq.~(\ref{eq:FL_loss}) indicates that as the loss rate increases from the ideal limit ($\eta = 0$, where $F_L = F_{\mathrm{ideal}}$) toward complete absorption ($\eta \to 1$), the decrease in $F_L$ depends critically on the ratio between $F_{\mathrm{ideal}}$ and $\langle \hat{n}_a \rangle$.

\begin{figure}[tph]
\centering
\includegraphics[width=0.85\columnwidth]{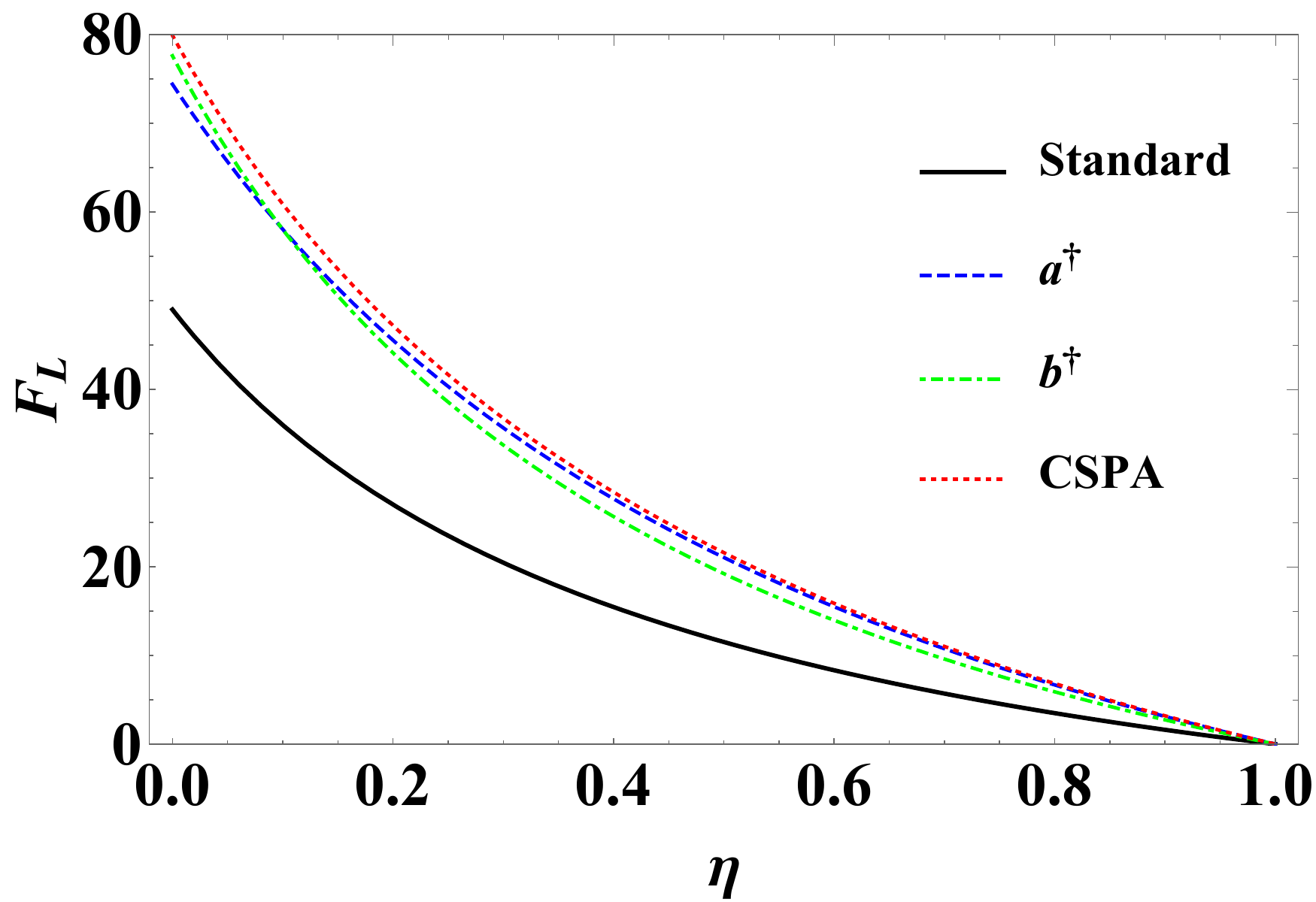}
\caption{QFI upper bound $F_L(\eta)$ from Eq.~(\ref{eq:FL_loss}) versus the photon loss rate $\eta$ ($g = 1$, $\alpha = 1$).}
\label{fig:12}
\end{figure}

Fig.~\ref{fig:12} shows $F_L(\eta)$ versus the photon loss rate $\eta$. As $\eta$ increases, $F_L(\eta)$ decreases monotonically for all schemes. Throughout the lossy regime, the PA-based schemes remain above the standard SU(1,1) baseline, and the optimized CSPA consistently outperforms localized single-path PAs.

\begin{figure}[tph]
\centering
\includegraphics[width=0.85\columnwidth]{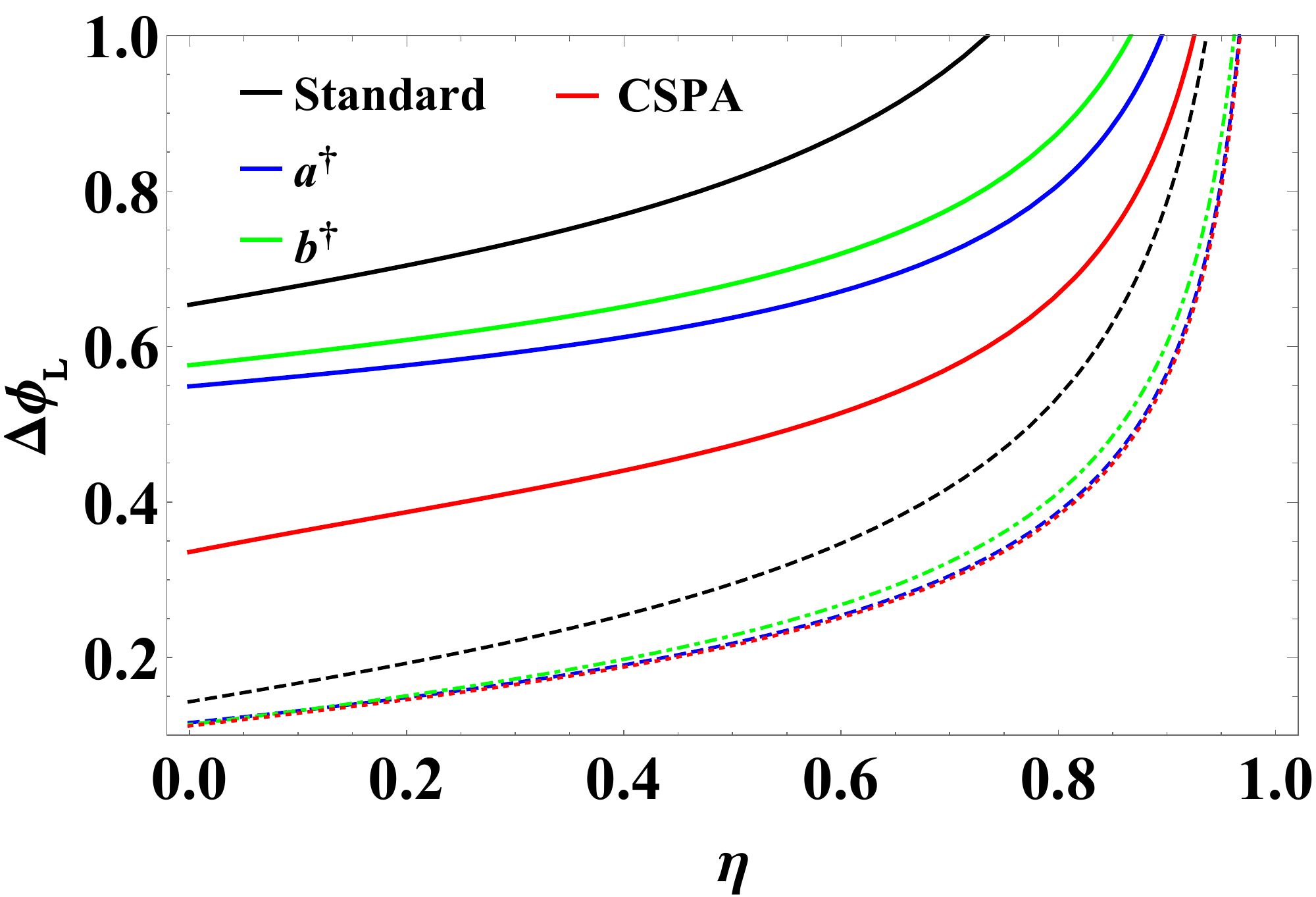}
\caption{Comparison of the optimized homodyne phase sensitivity $\Delta\phi_L$ (solid curves, symmetric losses $T_a = T_b = 1 - \eta$) and the purification-based lower bound $\Delta\phi_{\mathrm{QCRB}_L}$ (dashed curves) versus the photon loss rate $\eta$ ($g = 1$, $\alpha = 1$).}
\label{fig:13}
\end{figure}

From $F_L(\eta)$, we obtain the corresponding lower bound $\Delta\phi_{\mathrm{QCRB}_L} = 1/\sqrt{\nu F_L(\eta)}$ and compare it with $\Delta\phi_L$ as a function of $\eta$ in Fig.~\ref{fig:13}. Both quantities increase monotonically with $\eta$ for all schemes. Across the lossy regime, the PA-based schemes reduce both $\Delta\phi_L$ and $\Delta\phi_{\mathrm{QCRB}_L}$ relative to the standard SU(1,1) baseline, with the optimized CSPA attaining the smallest values for both. Moreover, CSPA keeps $\Delta\phi_L$ substantially closer to $\Delta\phi_{\mathrm{QCRB}_L}$ than the other schemes, confirming that its closer approach to the precision bound persists under internal photon loss.

\section{Discussion}
\label{sec:discussion}

\subsection{Intramode and intermode correlations}

To examine how the precision enhancement of CSPA relates to changes in the probe's photon-number statistics, we analyze its intramode and intermode correlations before phase encoding. Specifically, we evaluate the second-order coherence functions \cite{a12}: the intramode correlations $g_a^{(2)} = \langle \hat{a}^{\dagger 2} \hat{a}^2 \rangle / \langle \hat{a}^\dagger \hat{a} \rangle^2$ and $g_b^{(2)} = \langle \hat{b}^{\dagger 2} \hat{b}^2 \rangle / \langle \hat{b}^\dagger \hat{b} \rangle^2$ describe the photon statistics within modes $a$ and $b$, respectively, whereas the intermode correlation $g_{ab}^{(2)} = \langle \hat{a}^\dagger \hat{a} \hat{b}^\dagger \hat{b} \rangle / (\langle \hat{a}^\dagger \hat{a} \rangle \langle \hat{b}^\dagger \hat{b} \rangle)$ characterizes the cross-correlation between the two arms.

\begin{figure}[tph]
\centering
\includegraphics[width=0.85\columnwidth]{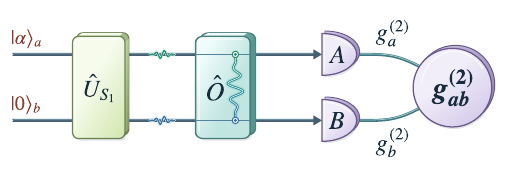}
\caption{Schematic of the intramode correlations $g_a^{(2)}$ and $g_b^{(2)}$ and the intermode correlation $g_{ab}^{(2)}$.}
\label{fig:correlation_sketch}
\end{figure}

Physically, $g_a^{(2)}$ and $g_b^{(2)}$ are proportional to the probabilities of simultaneously detecting two photons at detector A and detector B, respectively, whereas $g_{ab}^{(2)}$ corresponds to the simultaneous detection of one photon at detector A and one at detector B \cite{a12}, as schematically shown in Fig.~\ref{fig:correlation_sketch}.

These correlation functions are related to the photon-number variances $\langle\Delta^2\hat{n}_a\rangle$, $\langle\Delta^2\hat{n}_b\rangle$ and covariance $\mathrm{Cov}(\hat{n}_a, \hat{n}_b)$ by \cite{a13}
\begin{align}
\langle\Delta^2\hat{n}_a\rangle &= \langle\hat{n}_a\rangle + \langle\hat{n}_a\rangle^2\bigl(g_a^{(2)} - 1\bigr), \notag \\
\langle\Delta^2\hat{n}_b\rangle &= \langle\hat{n}_b\rangle + \langle\hat{n}_b\rangle^2\bigl(g_b^{(2)} - 1\bigr), \notag \\
\mathrm{Cov}(\hat{n}_a, \hat{n}_b) &= \langle\hat{n}_a\rangle\langle\hat{n}_b\rangle\bigl(g_{ab}^{(2)} - 1\bigr).
\end{align}
From Eq.~(\ref{eq:QFI_pure}), at fixed $\langle\hat{n}_a\rangle$, a larger $g_a^{(2)}$ increases the lossless QFI $F_{\mathrm{ideal}}$ \cite{a13,a14}, whereas $g_{ab}^{(2)}$ governs the photon-number covariance between the two arms.

\begin{figure}[tph]
\centering
\includegraphics[height=0.66\columnwidth]{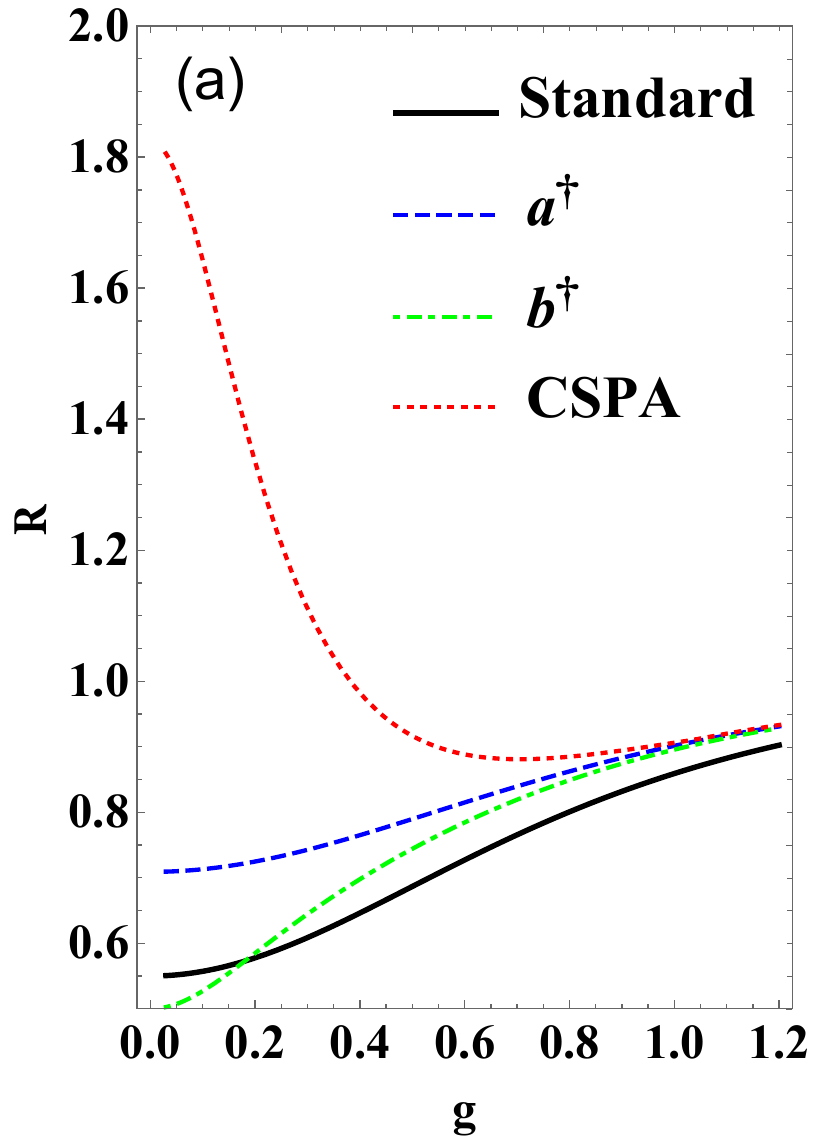}\hspace{0.01\columnwidth}%
\includegraphics[height=0.66\columnwidth]{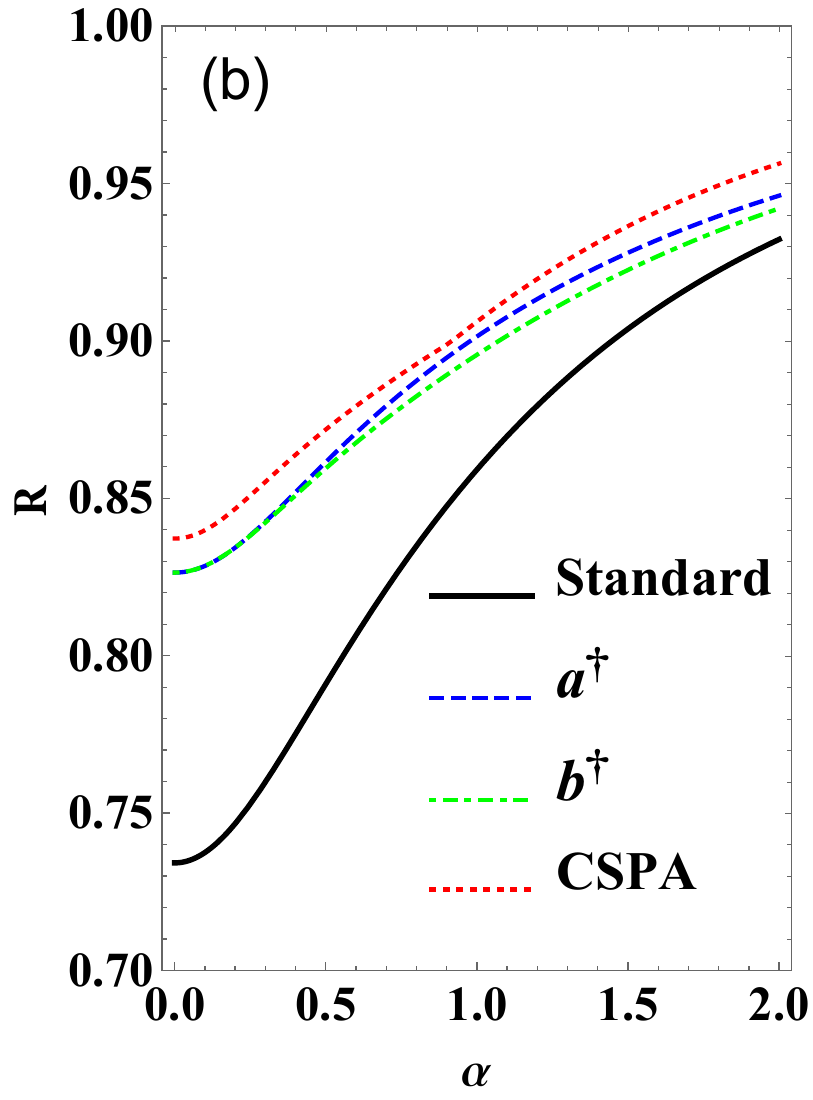}
\caption{Correlation ratio $R$ versus (a) the parametric gain $g$ ($\alpha = 1$) and (b) the coherent amplitude $\alpha$ ($g = 1$).}
\label{fig:15}
\end{figure}

To compare the relative strengths of the intramode and intermode correlations, we introduce the ratio $R = (g_a^{(2)} + g_b^{(2)}) / (2g_{ab}^{(2)})$. Fig.~\ref{fig:15} shows $R$ versus $g$ [Fig.~\ref{fig:15}(a)] and $\alpha$ [Fig.~\ref{fig:15}(b)]. Across both parameter ranges, the optimized CSPA scheme yields the largest $R$, exceeding both the standard SU(1,1) baseline and localized single-path PAs (most notably at small $g$), indicating that CSPA raises the relative weight of intramode over intermode intensity correlations. This shift is accompanied by a larger photon-number variance in the phase-sensing arm $a$, which in turn yields a higher QFI. Rather than necessarily increasing the intramode correlations in absolute terms, CSPA raises $R$ by suppressing intermode correlations more strongly than intramode ones, as seen in other non-Gaussian schemes \cite{14}. Such relative modulation improves the QFI-limited phase-estimation precision, consistent with earlier correlation-based studies of optical interferometry \cite{a12,a15}.

\subsection{Comparison at identical photon-number distributions}

\begin{figure*}[t]
\centering
\includegraphics[width=0.90\textwidth]{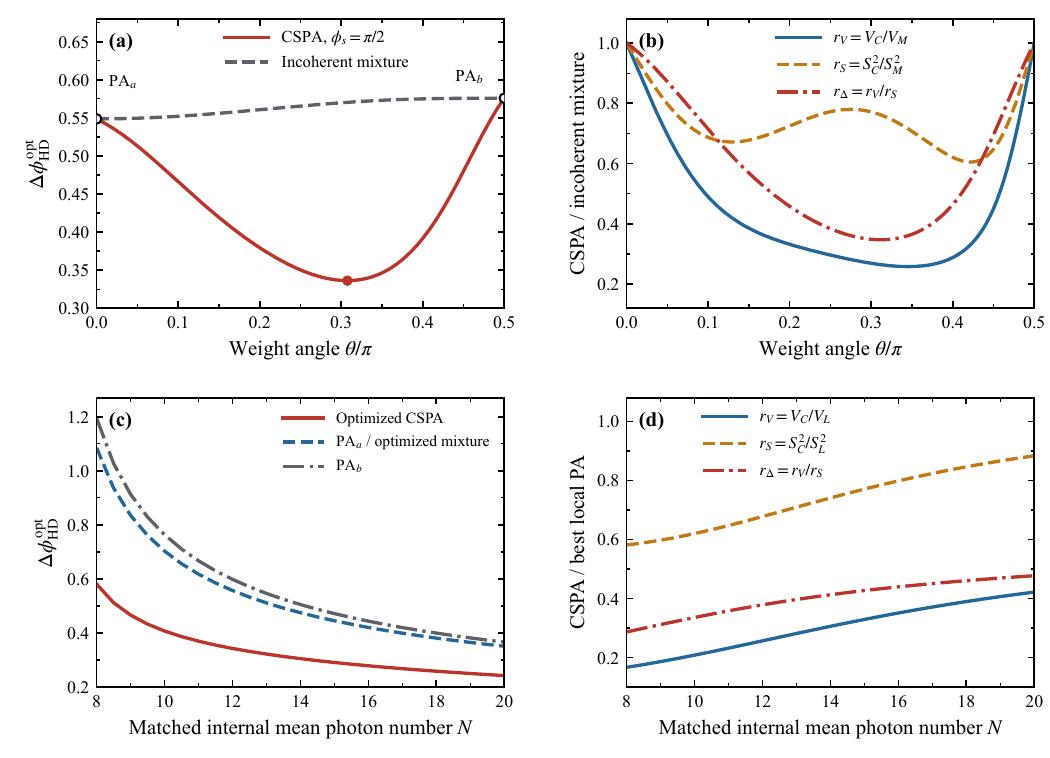}
\caption{Homodyne phase sensitivity and noise-response decomposition in the lossless case ($g = 1$, $T_a = T_b = 1$), with the working phase $\phi$ optimized separately for each state. (a) $\Delta\phi$ versus $\theta/\pi$ at $\alpha = 1$ and $\phi_s = \pi/2$, where $C$ denotes the coherent superposition and $M$ the incoherent mixture sharing the same joint photon-number distribution at each $\theta$; the red point marks the CSPA minimum. (b) Ratios $r_V = V_C/V_M$, $r_S = S_C^2/S_M^2$, and $r_\Delta = r_V/r_S = (\Delta\phi_C/\Delta\phi_M)^2$, where $V$ and $S^2$ are the output quadrature variance and squared phase-response slope, respectively. (c) $\Delta\phi$ at matched internal mean photon number $N$, obtained by adjusting $\alpha$ separately for each scheme; the optimized mixture and $\mathrm{PA}_a$ curves coincide within numerical precision. (d) The same ratios as in (b) for optimized CSPA relative to the better localized PA at each $N$.}
\label{fig:mechanism}
\end{figure*}

We compare the homodyne phase sensitivity of the CSPA state and the corresponding incoherent mixture at the same joint photon-number distribution, keeping all intensity correlations fixed to isolate the role of inter-path coherence. In the lossless case, letting $|G\rangle = \hat{U}_{S1}|\alpha, 0\rangle$, $|A\rangle = \hat{a}^\dagger|G\rangle$, and $|B\rangle = \hat{b}^\dagger|G\rangle$, we contrast the coherent superposition $|\psi_C\rangle$ with the mixture $\hat{\rho}_M$ obtained by removing the cross terms between the two PA paths,
\begin{align}
|\psi_C\rangle &= \frac{\cos\theta\,|A\rangle + e^{i\phi_s}\sin\theta\,|B\rangle}{\sqrt{Z_C}},
\label{eq:disc_C}\\
\hat{\rho}_M &= \frac{\cos^2\theta\,|A\rangle\langle A| + \sin^2\theta\,|B\rangle\langle B|}{Z_M},
\label{eq:disc_M}
\end{align}
where $Z_C$ and $Z_M$ are normalization constants. For real $\alpha$ and $g$, the number-basis amplitudes $\langle n_a, n_b|A\rangle$ and $\langle n_a, n_b|B\rangle$ are real. At $\phi_s = \pi/2$, the cross term in $|\langle n_a, n_b|\psi_C\rangle|^2$ vanishes, so for every $\theta$,
\begin{equation}
Z_C = Z_M,\qquad P_C(n_a, n_b) = P_M(n_a, n_b).
\label{eq:disc_sameP}
\end{equation}

Thus, the two states share identical intramode and intermode intensity correlations (the number-basis diagonal elements) and differ only in their off-diagonal coherences. As shown in Fig.~\ref{fig:mechanism}(a) at $g = \alpha = 1$, the CSPA curve reaches $\Delta\phi \simeq 0.33616$ at $\theta/\pi \simeq 0.30763$, whereas the mixture gives $\Delta\phi \simeq 0.57050$ at the same $\theta$, a 41.1\% reduction in $\Delta\phi$. With the joint photon-number distribution held fixed, the CSPA state yields a lower homodyne phase uncertainty than the corresponding incoherent mixture because it retains coherence between the two PA paths. Once this inter-path coherence is lost, the substantial homodyne gain vanishes even though all intensity correlations remain unchanged.

\subsection{Quadrature noise and phase response}

Because homodyne phase sensitivity depends on both output quadrature noise and phase-response slope, we decompose these two contributions to clarify the enhancement mechanism. In the lossless case, the output quadrature in terms of the internal modes is
\begin{equation}
\hat{X}_{\mathrm{out}}(\phi) = c_g\hat{X}_a(\phi) + s_g\hat{X}_b(0),
\end{equation}
where $c_g = \cosh g$, $s_g = \sinh g$, $\hat{X}_a(\phi) = (e^{-i\phi}\hat{a} + e^{i\phi}\hat{a}^\dagger)/\sqrt{2}$, and $\hat{X}_b(0) = (\hat{b} + \hat{b}^\dagger)/\sqrt{2}$. Its variance is
\begin{equation}
V_X = c_g^2 V_a + s_g^2 V_b + 2c_g s_g C_{ab},
\label{eq:disc_noise}
\end{equation}
with $V_a = \mathrm{Var}[\hat{X}_a(\phi)]$, $V_b = \mathrm{Var}[\hat{X}_b(0)]$, and $C_{ab} = \mathrm{Cov}[\hat{X}_a(\phi), \hat{X}_b(0)]$. The parameters $\theta$ and $\phi_s$ govern the inter-path interference terms in field moments such as $\langle\hat{a}^2\rangle$ and $\langle\hat{a}\hat{b}\rangle$ (entering $V_X$) as well as $\langle\hat{a}\rangle$ (determining the phase response). From Eq.~(\ref{eq:error_propagation}), the squared homodyne phase uncertainty is
\begin{equation}
(\Delta\phi_{\mathrm{HD}})^2 = \frac{V_X}{S_X^2}, \qquad
S_X^2 = \left|\partial_\phi\langle\hat{X}_{\mathrm{out}}\rangle\right|^2.
\label{eq:disc_ratio}
\end{equation}

At $\theta/\pi \simeq 0.30763$ (where the CSPA state and mixture share the same photon-number distribution), Fig.~\ref{fig:mechanism}(b) gives $V_C/V_M \simeq 0.2658$ and $S_C^2/S_M^2 \simeq 0.7655$ at their respective optimal phases: quadrature variance drops by 73.4\%, whereas the squared response drops by 23.4\%, lowering $V_X/S_X^2$ and hence $\Delta\phi$. Coherence between the two PA paths therefore improves homodyne sensitivity primarily by suppressing output quadrature noise.

Fig.~\ref{fig:mechanism}(c) compares the homodyne phase uncertainty at matched internal mean photon number $N$ ($g = 1$), where optimized CSPA yields a smaller $\Delta\phi$ than either localized PA at every sampled $N$; at $N = 12$, for example, $\Delta\phi = 0.34281$ for CSPA versus $0.55719$ for the better localized PA. Fig.~\ref{fig:mechanism}(d) shows the corresponding variance and slope-squared ratios, which at $N = 12$ are $0.2565$ and $0.6777$, respectively. Thus, at matched $N$, the stronger reduction in quadrature variance more than offsets the smaller decrease in squared phase-response slope, enabling optimized CSPA to outperform both localized PAs under homodyne detection.

\section{Conclusion}

In summary, we proposed a scheme to enhance phase estimation in an SU(1,1) interferometer via an internally tunable CSPA operation, and evaluated both the homodyne phase sensitivity and the QFI under lossless and internal-loss conditions. Optimizing the superposition weight $\theta$ and relative phase $\phi_s$ improves both metrics over the standard SU(1,1) interferometer and localized single-path PA while keeping homodyne sensitivity substantially closer to the QCRB. At a fixed total internal mean photon number $N$, optimized CSPA consistently outperforms localized single-path PA and surpasses the standard SU(1,1) baseline for $N > 8$. These advantages persist under internal photon loss, with the homodyne sensitivity surpassing the SQL even at 20\% loss.

The enhancements in QFI and homodyne sensitivity arise from distinct mechanisms. The QFI gain reflects an enlarged photon-number variance in the phase-sensing arm accompanied by a higher intramode-to-intermode intensity correlation ratio $R$. By contrast, the homodyne precision gain relies directly on inter-path coherence governed by $\theta$ and $\phi_s$: relative to both an incoherent mixture with the same joint photon-number distribution and localized single-path PA at matched $N$, CSPA yields a larger fractional reduction in output quadrature variance than in the squared phase-response slope, thereby lowering the phase uncertainty.

\begin{acknowledgments}
This work is supported by the National Natural Science Foundation of China (Grants No. 12564049 and 12664076), and the Jiangxi Provincial Natural Science Foundation (Grants No. 20262BAC200324 and 20242BAB26009).
\end{acknowledgments}\bigskip

\appendix
\section{Derivation of the generating functions}
\label{app:A}

In this appendix, we evaluate the normally ordered moments of the unnormalized state $|\widetilde{\psi}\rangle = \hat{O}\hat{U}_{S1}|\Psi_{\mathrm{in}}\rangle$,
\begin{equation}
\begin{aligned}
\Omega_{x_1,y_1,x_2,y_2} &= \langle \Psi_{\mathrm{in}} |
\hat{U}_{S1}^\dagger \hat{O}^\dagger \bigl[(\hat{a}^\dagger)^{x_1}
\hat{a}^{y_1} (\hat{b}^\dagger)^{x_2} \hat{b}^{y_2}\bigr] \\
&\quad \times \hat{O} \hat{U}_{S1} | \Psi_{\mathrm{in}} \rangle.
\end{aligned} \tag{A1}
\end{equation}

Because direct expansion of $\hat{O} = \cos\theta\,\hat{a}^\dagger + e^{i\phi_s}\sin\theta\,\hat{b}^\dagger$ and $\hat{O}^\dagger = \cos\theta\,\hat{a} + e^{-i\phi_s}\sin\theta\,\hat{b}$ is cumbersome, we introduce six auxiliary variables $\{\gamma_1,\dots,\gamma_6\}$ associated with $\hat{O}^\dagger$, $\hat{O}$, $\hat{a}^\dagger$, $\hat{a}$, $\hat{b}^\dagger$, and $\hat{b}$, respectively, so that each operator is generated by the corresponding partial derivative $\partial/\partial\gamma_i$ evaluated at $\{\gamma_i\} = 0$.

Applying the Baker-Campbell-Hausdorff formula and normal ordering to the resulting exponential expectation value over $|\Psi_{\mathrm{in}}\rangle = |\alpha\rangle_a |0\rangle_b$ yields \cite{14}
\begin{align}
\Omega_{x_1,y_1,x_2,y_2} &=
\frac{\partial^{2+x_1+y_1+x_2+y_2}}{\partial\gamma_1 \partial\gamma_2
\partial\gamma_3^{x_1} \partial\gamma_4^{y_1} \partial\gamma_5^{x_2} \partial\gamma_6^{y_2}} \notag \\
&\quad \times \exp(w_4)\bigg|_{\{\gamma_i\}=0}, \tag{A2}
\end{align}
where
\begin{equation}
w_4 = w_1 + w_2 \alpha^* + w_3 \alpha, \tag{A3}
\end{equation}
with
\begin{align}
w_1 &= \gamma_1 \gamma_3 \cos\theta + \gamma_1 \gamma_5 e^{-i\phi_s} \sin\theta + \gamma_1 \gamma_2 \notag \\
&\quad + \gamma_2 \gamma_4 \cos\theta + \gamma_2 \gamma_6 e^{i\phi_s} \sin\theta \notag \\
&\quad - (\gamma_1 e^{-i\phi_s} \sin\theta + \gamma_6) \sinh g \notag \\
&\qquad \times \bigl[(\gamma_1 \cos\theta + \gamma_4) \cosh g \notag \\
&\qquad\quad - (\gamma_2 e^{i\phi_s} \sin\theta + \gamma_5) \sinh g\bigr] \notag \\
&\quad - (\gamma_2 \cos\theta + \gamma_3) \sinh g \notag \\
&\qquad \times \bigl[(\gamma_2 e^{i\phi_s} \sin\theta + \gamma_5) \cosh g \notag \\
&\qquad\quad - (\gamma_1 \cos\theta + \gamma_4) \sinh g\bigr], \tag{A4}
\end{align}
\begin{align}
w_2 &= (\gamma_2 \cos\theta + \gamma_3) \cosh g \notag \\
&\quad - (\gamma_1 e^{-i\phi_s} \sin\theta + \gamma_6) \sinh g, \tag{A5}
\end{align}
\begin{align}
w_3 &= (\gamma_1 \cos\theta + \gamma_4) \cosh g \notag \\
&\quad - (\gamma_2 e^{i\phi_s} \sin\theta + \gamma_5) \sinh g. \tag{A6}
\end{align}
Taking the indicated partial derivatives of $\exp(w_4)$ and setting $\gamma_1 = \dots = \gamma_6 = 0$ yields any required moment $\Omega_{x_1,y_1,x_2,y_2}$.

\section{Analytical expressions for phase sensitivity}
\label{app:B}

This appendix gives the analytical output moments required to evaluate the homodyne phase sensitivity under symmetric internal photon losses ($T_a = T_b = T \in [0, 1]$), where $T = 1$ recovers the lossless limit.

Using the normally ordered moments $\Omega_{x_1,y_1,x_2,y_2}$ from Appendix~\ref{app:A}, the expectation value of the output quadrature $\hat{X} = (\hat{a}^\dagger + \hat{a})/\sqrt{2}$ is
\begin{align}
\langle\hat{X}\rangle &= \frac{\lambda^2\sqrt{T}}{\sqrt{2}}\Bigl[\cosh g\bigl(e^{i\phi}\Omega_{1,0,0,0} + e^{-i\phi}\Omega_{0,1,0,0}\bigr) \notag \\
&\quad + \sinh g\bigl(\Omega_{0,0,0,1} + \Omega_{0,0,1,0}\bigr)\Bigr],
\tag{B1}
\end{align}
where $\lambda = \Omega_{0,0,0,0}^{-1/2}$ is the normalization constant. Its phase derivative is
\begin{equation}
\frac{\partial\langle\hat{X}\rangle}{\partial\phi} = \frac{i\lambda^2\sqrt{T}}{\sqrt{2}}\cosh g\bigl(e^{i\phi}\Omega_{1,0,0,0} - e^{-i\phi}\Omega_{0,1,0,0}\bigr).
\tag{B2}
\end{equation}

Similarly, the second moment $\langle\hat{X}^2\rangle = \frac{1}{2}\langle(\hat{a}_{\mathrm{out}}^\dagger + \hat{a}_{\mathrm{out}})^2\rangle$ evaluates to
\begin{align}
\langle\hat{X}^2\rangle &= \frac{\lambda^2}{2}\Bigl\{T\cosh^2 g\bigl(e^{2i\phi}\Omega_{2,0,0,0} + e^{-2i\phi}\Omega_{0,2,0,0}\bigr) \notag \\
&\quad + T\sinh^2 g\bigl(\Omega_{0,0,0,2} + \Omega_{0,0,2,0}\bigr) \notag \\
&\quad + T\sinh(2g)\bigl(e^{i\phi}\Omega_{1,0,0,1} + e^{-i\phi}\Omega_{0,1,1,0}\bigr) \notag \\
&\quad + 2T\cosh^2 g\,\Omega_{1,1,0,0} \notag \\
&\quad + T\sinh(2g)\bigl(e^{-i\phi}\Omega_{0,1,0,1} + e^{i\phi}\Omega_{1,0,1,0}\bigr) \notag \\
&\quad + 2\sinh^2 g\Bigl(T\Omega_{0,0,1,1} + \frac{1}{\lambda^2}\Bigr) + \frac{1}{\lambda^2}\Bigr\}.
\tag{B3}
\end{align}

Substituting Eqs.~(B1)--(B3) into Eq.~(\ref{eq:error_propagation}) yields the homodyne phase sensitivity $\Delta\phi$ for arbitrary symmetric transmissivity $T$, reducing to the lossless expression at $T = 1$.

\section{Derivation of the quantum Fisher information}
\label{app:C}

This appendix details the derivation of the QFI under both ideal lossless and internal photon-loss conditions.

\subsection{Ideal case}

In the lossless limit ($T = 1$), the probe state remains pure. Let $|\Psi_0\rangle = \lambda\hat{O}\hat{U}_{S1}|\Psi_{\mathrm{in}}\rangle$ denote the normalized state immediately before phase encoding, so that after $\hat{U}_\phi = \exp(-i\phi\hat{n}_a)$ the state is $|\Psi\rangle = \hat{U}_\phi|\Psi_0\rangle$. Its phase derivative is
\begin{equation}
|\Psi'\rangle = \frac{\partial|\Psi\rangle}{\partial\phi} = -i\hat{n}_a|\Psi\rangle.
\tag{C1}
\end{equation}

For a pure state, the QFI is
\begin{align}
F_{\mathrm{ideal}} &= 4\bigl(\langle\Psi'|\Psi'\rangle - \bigl|\langle\Psi'|\Psi\rangle\bigr|^2\bigr) \notag \\
&= 4\langle\Delta^2\hat{n}_a\rangle = 4\bigl(\langle\hat{n}_a^2\rangle - \langle\hat{n}_a\rangle^2\bigr).
\tag{C2}
\end{align}
From Appendix~\ref{app:A}, the required photon-number moments are
\begin{align}
\langle\hat{n}_a\rangle &= \lambda^2\Omega_{1,1,0,0},
\tag{C3} \\
\langle\hat{n}_a^2\rangle &= \langle\hat{a}^{\dagger 2}\hat{a}^2 + \hat{a}^\dagger\hat{a}\rangle = \lambda^2\bigl(\Omega_{2,2,0,0} + \Omega_{1,1,0,0}\bigr).
\tag{C4}
\end{align}
Substituting Eqs.~(C3) and (C4) into Eq.~(C2) gives
\begin{equation}
F_{\mathrm{ideal}} = 4\lambda^2\Bigl[\bigl(\Omega_{2,2,0,0} + \Omega_{1,1,0,0}\bigr) - \lambda^2\bigl(\Omega_{1,1,0,0}\bigr)^2\Bigr].
\tag{C5}
\end{equation}

\subsection{Lossy case}

When mode $a$ experiences internal photon loss at rate $\eta = 1 - T$ while mode $b$ remains lossless, the probe evolves into a mixed state $\hat{\rho}_\phi$. Because linear loss into vacuum commutes with $\hat{U}_\phi$ on the reduced optical state, the lossy channel can be purified in an enlarged Hilbert space containing the environmental vacuum mode $a_v$ (annihilation operator $\hat{a}_v$) as $|\Psi_S\rangle = \hat{U}_{Ba}\hat{U}_\phi|0\rangle_{a_v}|\Psi_0\rangle$. The mixed-state QFI $F(\hat{\rho}_\phi)$ is upper-bounded by the QFI $C_Q$ of any purification of $\hat{\rho}_\phi$, i.e., $F(\hat{\rho}_\phi) \le C_Q$ \cite{a8}. Introducing a variational phase gauge parameter $x$ on the environmental Fock states, we construct the phase-dependent Kraus operators
\begin{equation}
\hat{\Pi}_l(\eta, \phi, x) = \sqrt{\frac{\eta^l}{l!}}\,e^{i\phi x l}(1-\eta)^{\hat{n}_a/2}\hat{a}^l e^{-i\phi\hat{n}_a}.
\tag{C6}
\end{equation}
The purification QFI is $C_Q(x) = 4\bigl(\langle\hat{H}_1\rangle - \langle\hat{H}_2\rangle^2\bigr)$, where expectation values are evaluated in $|\Psi_0\rangle$ and the Hermitian operators $\hat{H}_1$ and $\hat{H}_2$ are defined by
\begin{align}
\hat{H}_1 &= \sum_{l=0}^\infty \frac{d\hat{\Pi}_l^\dagger}{d\phi}\frac{d\hat{\Pi}_l}{d\phi},
\tag{C7} \\
\hat{H}_2 &= i\sum_{l=0}^\infty \hat{\Pi}_l^\dagger\frac{d\hat{\Pi}_l}{d\phi}.
\tag{C8}
\end{align}

Evaluating the sums over $l$ yields
\begin{align}
\hat{H}_1 &= (1 - x\eta)^2\hat{n}_a^2 + x^2\eta(1-\eta)\hat{n}_a,
\tag{C9} \\
\hat{H}_2 &= (1 - x\eta)\hat{n}_a.
\tag{C10}
\end{align}
Substituting Eqs.~(C9) and (C10) into $C_Q(x)$ gives
\begin{equation}
C_Q(x) = 4\Bigl[(1 - x\eta)^2\langle\Delta^2\hat{n}_a\rangle + x^2\eta(1-\eta)\langle\hat{n}_a\rangle\Bigr].
\tag{C11}
\end{equation}
Minimizing $C_Q(x)$ via $\partial C_Q(x)/\partial x = 0$ yields the optimal parameter
\begin{equation}
x_{\mathrm{opt}} = \frac{\langle\Delta^2\hat{n}_a\rangle}{\eta\langle\Delta^2\hat{n}_a\rangle + (1-\eta)\langle\hat{n}_a\rangle}.
\tag{C12}
\end{equation}
Substituting Eq.~(C12) into Eq.~(C11) and using $F_{\mathrm{ideal}} = 4\langle\Delta^2\hat{n}_a\rangle$, we obtain the analytical upper bound on the lossy QFI,
\begin{equation}
F_L(\eta) = \min_x C_Q(x) = \frac{4(1-\eta)F_{\mathrm{ideal}}\langle\hat{n}_a\rangle}{\eta F_{\mathrm{ideal}} + 4(1-\eta)\langle\hat{n}_a\rangle}.
\tag{C13}
\end{equation}

\end{document}